\documentclass[aps,pra,11pt,superscriptaddress,nobibnotes,reprint,onecolumn]{revtex4-2}

\usepackage[T1]{fontenc}                
\usepackage[utf8]{inputenc}             
\usepackage[english]{babel}             
\usepackage[protrusion=false]{microtype}

\usepackage{amsmath}                    
\usepackage{amssymb, amsfonts, mathrsfs}
\usepackage{array}                      
\usepackage{bm}                          
\usepackage{mathtools}                   
\usepackage{physics}                      

\usepackage{dcolumn}                     
\usepackage{booktabs}                     
\usepackage{diagbox} 

\usepackage{graphicx}
\usepackage{float}

\usepackage{xcolor}                       
\definecolor{dullmagenta}{rgb}{0.4,0,0.4}
\definecolor{darkblue}{rgb}{0,0,0.4}
\definecolor{medblue}{rgb}{0,0,0.6}
\definecolor{lightblue}{rgb}{0,0,0.8}

\usepackage{hyperref}
\hypersetup{
    colorlinks=true,                       
    breaklinks=true,                        
    linkcolor=lightblue,
    citecolor=lightblue,
    urlcolor=lightblue,
    filecolor=dullmagenta,
}
\usepackage[all]{hypcap}                  
\begin{document}
\makeatletter
\renewcommand{\frontmatter@abstractheading}{%
  \par
  \begingroup
  \centering\textbf{Abstract}\par
  \endgroup
  \smallskip
}
\makeatother
\renewcommand{\thetable}{\arabic{table}}
\renewcommand{\bibnumfmt}[1]{#1.}


\title{Robust spin qubit with fidelity exceeding 99.9\% enabled by frequency-modulated concatenated continuous driving}

\author{Wei-Zhu Liao}
\thanks{These authors contributed equally to this work.}
\affiliation{Laboratory of Quantum Information, University of Science and Technology of China, Hefei, Anhui 230026, China}
\affiliation{Anhui Province Key Laboratory of Quantum Network, University of Science and Technology of China, Anhui 230026, China}
\affiliation{CAS Center for Excellence and Synergetic Innovation Center in Quantum Information and Quantum Physics, University of Science and Technology of China, Hefei, Anhui 230026, China}

\author{Ao-Ran Li}
\thanks{These authors contributed equally to this work.}
\affiliation{Laboratory of Quantum Information, University of Science and Technology of China, Hefei, Anhui 230026, China}
\affiliation{Anhui Province Key Laboratory of Quantum Network, University of Science and Technology of China, Anhui 230026, China}
\affiliation{CAS Center for Excellence and Synergetic Innovation Center in Quantum Information and Quantum Physics, University of Science and Technology of China, Hefei, Anhui 230026, China}

\author{Zhen-Zhen Kong}
\affiliation{Beijing Superstring Academy of Memory Technology, Beijing 100176, China}

\author{Rong-Long Ma}
\affiliation{Laboratory of Quantum Information, University of Science and Technology of China, Hefei, Anhui 230026, China}
\affiliation{Anhui Province Key Laboratory of Quantum Network, University of Science and Technology of China, Anhui 230026, China}
\affiliation{CAS Center for Excellence and Synergetic Innovation Center in Quantum Information and Quantum Physics, University of Science and Technology of China, Hefei, Anhui 230026, China}

\author{Ning Chu}
\affiliation{Laboratory of Quantum Information, University of Science and Technology of China, Hefei, Anhui 230026, China}
\affiliation{Anhui Province Key Laboratory of Quantum Network, University of Science and Technology of China, Anhui 230026, China}
\affiliation{CAS Center for Excellence and Synergetic Innovation Center in Quantum Information and Quantum Physics, University of Science and Technology of China, Hefei, Anhui 230026, China}

\author{Jia-Lu Wang}
\affiliation{Laboratory of Quantum Information, University of Science and Technology of China, Hefei, Anhui 230026, China}
\affiliation{Anhui Province Key Laboratory of Quantum Network, University of Science and Technology of China, Anhui 230026, China}
\affiliation{CAS Center for Excellence and Synergetic Innovation Center in Quantum Information and Quantum Physics, University of Science and Technology of China, Hefei, Anhui 230026, China}

\author{Sheng-Kai Zhu}
\affiliation{Laboratory of Quantum Information, University of Science and Technology of China, Hefei, Anhui 230026, China}
\affiliation{Anhui Province Key Laboratory of Quantum Network, University of Science and Technology of China, Anhui 230026, China}
\affiliation{CAS Center for Excellence and Synergetic Innovation Center in Quantum Information and Quantum Physics, University of Science and Technology of China, Hefei, Anhui 230026, China}

\author{Chu Wang}
\affiliation{Laboratory of Quantum Information, University of Science and Technology of China, Hefei, Anhui 230026, China}
\affiliation{Anhui Province Key Laboratory of Quantum Network, University of Science and Technology of China, Anhui 230026, China}
\affiliation{CAS Center for Excellence and Synergetic Innovation Center in Quantum Information and Quantum Physics, University of Science and Technology of China, Hefei, Anhui 230026, China}

\author{Yi-Fan Lu}
\affiliation{Laboratory of Quantum Information, University of Science and Technology of China, Hefei, Anhui 230026, China}
\affiliation{Anhui Province Key Laboratory of Quantum Network, University of Science and Technology of China, Anhui 230026, China}
\affiliation{CAS Center for Excellence and Synergetic Innovation Center in Quantum Information and Quantum Physics, University of Science and Technology of China, Hefei, Anhui 230026, China}

\author{Yi Jin}
\affiliation{Laboratory of Quantum Information, University of Science and Technology of China, Hefei, Anhui 230026, China}
\affiliation{Anhui Province Key Laboratory of Quantum Network, University of Science and Technology of China, Anhui 230026, China}
\affiliation{CAS Center for Excellence and Synergetic Innovation Center in Quantum Information and Quantum Physics, University of Science and Technology of China, Hefei, Anhui 230026, China}

\author{Gui-Lei Wang}
\email[Corresponding author: ] {guilei.wang@bjsamt.org.cn}
\affiliation{Beijing Superstring Academy of Memory Technology, Beijing 100176, China}
\affiliation{Hefei National Laboratory, Hefei 230088, China}

\author{Gang Cao}
\affiliation{Laboratory of Quantum Information, University of Science and Technology of China, Hefei, Anhui 230026, China}
\affiliation{Anhui Province Key Laboratory of Quantum Network, University of Science and Technology of China, Anhui 230026, China}
\affiliation{CAS Center for Excellence and Synergetic Innovation Center in Quantum Information and Quantum Physics, University of Science and Technology of China, Hefei, Anhui 230026, China}
\affiliation{Hefei National Laboratory, Hefei 230088, China}

\author{Hai-Ou Li}
\email[Corresponding author: ] {haiouli@ustc.edu.cn}
\affiliation{Laboratory of Quantum Information, University of Science and Technology of China, Hefei, Anhui 230026, China}
\affiliation{Anhui Province Key Laboratory of Quantum Network, University of Science and Technology of China, Anhui 230026, China}
\affiliation{CAS Center for Excellence and Synergetic Innovation Center in Quantum Information and Quantum Physics, University of Science and Technology of China, Hefei, Anhui 230026, China}
\affiliation{Hefei National Laboratory, Hefei 230088, China}

\author{Guo-Ping Guo}
\affiliation{Laboratory of Quantum Information, University of Science and Technology of China, Hefei, Anhui 230026, China}
\affiliation{Anhui Province Key Laboratory of Quantum Network, University of Science and Technology of China, Anhui 230026, China}
\affiliation{CAS Center for Excellence and Synergetic Innovation Center in Quantum Information and Quantum Physics, University of Science and Technology of China, Hefei, Anhui 230026, China}
\affiliation{Hefei National Laboratory, Hefei 230088, China}
\affiliation{Origin Quantum Computing Company Limited, Hefei, Anhui 230088, China}

\date{\today}

\begin{abstract}
High-fidelity and robust qubit control is a fundamental requirement for scalable fault-tolerant quantum computation. In semiconductor platforms, however, achieving this goal is particularly challenging due to the presence of substantial charge noise. Here, we introduce a frequency-modulated concatenated continuous drive (FM-CCD) scheme to overcome this challenge, demonstrating a high-performance single qubit in a silicon metal-oxide-semiconductor (SiMOS) quantum dot. The FM-CCD technique dramatically enhances the qubit's resilience to noise: it extends the dephasing time $T_{2}^{*}$ from 650.6 ns to 90.7 $\mu$s and improves the Rabi coherence time $T_{2}^\mathrm{Rabi}$ from 18.9 $\mu$s to 101.1 $\mu$s. Furthermore, the idle gate fidelity is elevated from 96.93\% to 99.67\%, while the fidelities of the $X_{\pi/2}$ and $Y_{\pi/2}$ gates reach 99.96\% and 99.95\%, respectively. Subsequent error analysis confirms the robustness of the FM-CCD qubit in the presence of strong charge noise, and theoretical fidelity simulations quantitatively support this result. Moreover, we confirm that the FM-CCD single-qubit gate is compatible with bare two-qubit operations. Together, the above results demonstrate FM-CCD as a promising method for scalable fault-tolerant quantum computing based on silicon spin qubits.
\end{abstract}

\setcounter{secnumdepth}{0}
\setcitestyle{super,sort&compress}
\maketitle


\section{Introduction}\label{sec1}

Spin qubits in semiconductor quantum dots constitute a promising platform for scalable, universal quantum computing\cite{PhysRevA.57.120,10.1093/nsr/nwy153,Stano2022}.  Recently, substantial experimental advances have been reported, including long coherence time\cite{Veldhorst2014}, high fidelity single qubit gates\cite{Yoneda2017,Yang2019,Zhou2025,Lawrie2023}, and high fidelity two qubit gates\cite{Xue2022,Noiri2022}. Nevertheless, the gate fidelity of spin qubits remains constrained by their coherence properties, which are predominantly limited by hyperfine interactions with nuclear spins\cite{PhysRevLett.88.186802,PhysRevB.83.165301,Petta2005} and by charge noise\cite{Bermeister2014,PhysRevB.89.195302,RevModPhys.95.025003}. The former can be effectively suppressed through material improvements such as isotopic purification\cite{Veldhorst2014,Eng2015}. The latter, however, originates largely from defects in the oxide layer and interface states within the device, manifesting predominantly as low-frequency fluctuations\cite{RevModPhys.95.025003}. This is particularly exacerbated when spin qubits are operated via electric dipole spin resonance (EDSR)\cite{PioroLadrire2008,Nowack2007,Takeda2016}. In this approach, a micromagnet is used to create an artificial spin–orbit coupling (SOC), which simultaneously opens a pathway for charge noise to couple to the qubit, introducing low-frequency noise in both the qubit frequency and the driving field amplitude\cite{Kha2015,RevModPhys.95.025003}. Moreover, even driven gates such as \( X_{\pi/2} \) benefit from the continuous microwave drive, which acts as an intrinsic source of dynamical decoupling, providing protection against low-frequency noise, primarily the qubit frequency fluctuations arising from charge noise. In contrast, the idle gate---typically implemented in the absence of microwave drive---lacks such a protective mechanism. It is therefore passively exposed to the full spectrum of low-frequency charge noise, making it the most error-prone single-qubit operation\cite{Laucht2016}. This vulnerability exacts a significant toll in multi-qubit circuits, where idle qubits are commonplace\cite{Tanttu2024,Vahapoglu2021,PhysRevA.104.062415}. Therefore, improving the
fidelity of the identity gate is of comparable importance.

The dressed-state approach offers a promising solution for suppressing the low-frequency noise and has been experimentally validated across diverse quantum platforms, including trapped atoms\cite{PhysRevLett.110.263002,Timoney2011} and nitrogen-vacancy (NV) centers in diamond\cite{PhysRevA.99.063812,PhysRevLett.113.237601}. Notably, it has been successfully implemented as a dressed qubit in silicon\cite{Laucht2016,Tsoukalas2026}. By encoding the qubit into dressed states along the equatorial plane of the Bloch sphere, this method decouples it from the qubit frequency fluctuations along the polar axis caused by charge noise, thereby significantly extending the coherence time. However, this method faces a significant limitation: it cannot suppress noise at frequencies close to the Rabi frequency, which typically arises from amplitude fluctuations of the driving field\cite{PhysRevA.104.062415,Cai2012,Cohen2016}. 

To overcome this inherent limitation, the concatenated continuous driving (CCD) protocol has been proposed \cite{Cai2012,Cohen2016,Wang2020}. The core idea of CCD is to apply a concatenated sequence of continuous driving fields with reduced intensities so that each additional field suppresses noise originating from the preceding one. Specifically, by introducing a second-order driving field, fluctuations in the amplitude of the first-order drive—which limit the coherence of the dressed qubit—can be effectively suppressed. This hierarchical noise protection makes the CCD approach fundamentally more robust than the dressed-state method. Originally developed from NV centers\cite{Cai2012,PhysRevA.96.013850}, the CCD approach has recently been implemented to create a CCD qubit in natural silicon metal-oxide-semiconductor (SiMOS) devices\cite{Kuno2026}. This implementation extends coherence times and achieves an average gate fidelity of up to 99.1\%. While prior work in natural silicon has demonstrated the coherence benefits of CCD in the presence of nuclear noise, it remained unclear whether this approach would retain its effectiveness in isotopically purified devices, where charge noise dominates. Moreover, a systematic characterization of gate fidelities---particularly the idle gate---has been lacking, and it remains unknown how to combine the FM-CCD single-qubit gate with two-qubit operations so that the scheme can be effectively employed in large-scale quantum algorithms.

Here, we demonstrate a single-spin qubit in an isotopically purified SiMOS quantum dot. We first characterize its bare qubit properties, achieving a Rabi frequency of 2.36 MHz with a corresponding Rabi coherence time $T_{2}^\mathrm{Rabi}$ of 18.9 $\mu$s. Under significant charge noise, the qubit dephasing time is measured at 650.6 ns, which can be extended to 30.4 $\mu$s via a Hahn-echo sequence. Furthermore, we benchmark single-qubit gate fidelities across a range of Rabi frequencies using gate set tomography (GST)\cite{Nielsen2021}. The results show that the fidelity of the idle gate is severely limited by charge noise and can only be raised to a maximum of 98.3\%. To overcome this limitation and to achieve improved gate fidelity, we then introduce a frequency-modulation concatenated continuous driving (FM-CCD) qubit. The FM-CCD qubit exhibits significantly enhanced coherence, with $T_{2}^\mathrm{Rabi}$ extended to 101.1 $\mu$s and $T_{2}^{*}$ to 90.7 $\mu$s. Consequently, the $X_{\pi/2}$ and $Y_{\pi/2}$ gate fidelities now exceed 99.9\% across multiple Rabi frequencies, and the idle gate fidelity is extended to 99\%, surpassing the fault-tolerant threshold\cite{PhysRevA.86.032324}. GST noise analysis confirms that the CCD approach dramatically suppresses stochastic gate errors originating from low-frequency charge noise, in agreement with our theoretical simulations. Moreover, we introduce a method to combine the FM-CCD single-qubit gate with bare two-qubit operations. Our work demonstrates that the FM-CCD scheme effectively suppresses charge noise in isotopically purified silicon and systematically enhances the fidelities of single-qubit gates (including the idle gate). These results establish FM-CCD as a promising approach for scalable fault-tolerant quantum computing with silicon-based spin qubits.

\section{Results}

\subsection{Device and bare qubit properties}

\begin{figure}[H]
\includegraphics[width=1\textwidth]{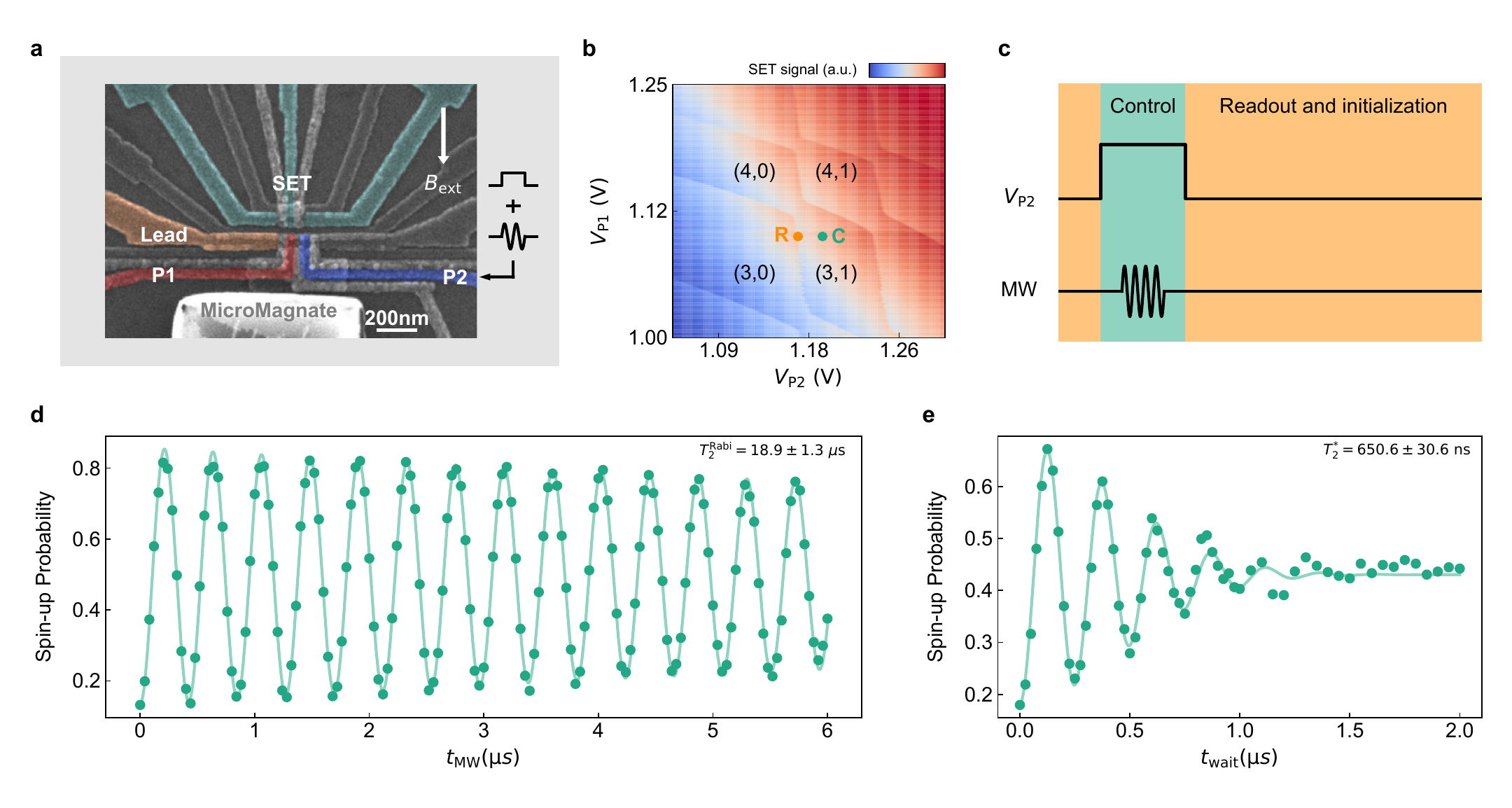}%
\caption{\textbf{Device and bare qubit properties.} 
\textbf{a}. a False color scanning electron microscope image of the device. The green gates form a single electron transistor used for charge sensing. Electrons are confined under gates P1 (red) and P2 (blue), with tunneling to the reservoir controlled by the lead gate (orange). The qubit studied in this work is formed under gate P2. A micro-magnet positioned at the base of the device enables electric dipole spin resonance control. The white arrow indicates the direction of the external magnetic field $B_\mathrm{ext}$.  
\textbf{b}. Charge stability diagram of DQDs. $(N_1, N_2)$ represent the number of electrons under gates P1 and P2. Points R and C mark the operating positions for spin readout and control.
\textbf{c}. Pulse sequence for spin readout and control. Square pulses (readout and initialization) and microwave pulses (control) are both applied to gate P2.
\textbf{d}. Rabi oscillations of bare qubit at Rabi frequency of $2.36$ MHz with $T_2^\mathrm{Rabi} = 18.9$ $\mu$s. The data are fitted to {\small$P_\uparrow = A \exp(-t_\mathrm{MW}/T_2^\mathrm{Rabi}) \cos(2\pi f_\mathrm{Rabi} t_\mathrm{MW}) + P$}, where $t_\mathrm{MW}$ is the length of the control pulse. 
\textbf{e}. Ramsey fringe experiment of bare qubit, fitted to a dephasing time $T_2^* = 650.6$ ns. The data is fitted to a sinusoidal exponential decay {\small$P_\uparrow = A \exp(-t_\mathrm{wait}/T_2^*)^{B} \cos(2\pi f_\mathrm{det} t_\mathrm{wait}) + P$}, with an exponent $B = 1.95$. Here, $t_\mathrm{wait}$ is the idling time during the Ramsey sequence.}\label{fig1}
\end{figure}

The double quantum dot (DQD) device is characterized by a false-colored scanning electron microscope (SEM) image in Fig.\,\ref{fig1}a (further fabrication details can be found in Ref.~\cite{Ni2025}). As illustrated, a single-electron transistor (SET) is located on top of the sample for measuring the electron spin states. Below it are DQDs, capacitively coupled to the SET. The quantum dots are defined by plunger gates P1 and P2, with the electron under gate P2 selected to form the single qubit. Beneath the DQDs, a micro-magnet generates a magnetic field gradient for spin-qubit control via EDSR. An external in-plane magnetic field $B_0$ of 800~mT is applied to define the spin qubit through Zeeman splitting, corresponding to a Larmor frequency of 25.623~GHz. The direction of the external magnetic field was carefully selected in order to achieve the optimal Rabi frequency for the qubit\cite{Chu2025}. Both microwave pulses and square-wave voltage signals are applied to gate P2. 

The charge stability diagram of the DQDs is displayed in Fig.\,\ref{fig1}b, where the number $N_i$ in parentheses indicates the number of electrons under gate $P_i$. The operating points for readout and control are marked by an orange dot and a green dot, respectively. We employ the Elzerman approach for readout\cite{Elzerman2004}, as illustrated in Fig.\,\ref{fig1}c. At the control point, microwave pulses are applied to manipulate the spin qubit. Single-shot readout is performed at the readout point, where the spin is simultaneously initialized. The following two figures summarize fundamental bare qubit properties. Fig.\,\ref{fig1}d shows Rabi oscillations with a frequency $f_\mathrm{Rabi} = 2.36$~MHz and a coherence time $T_2^\mathrm{Rabi} = 18.9$~$\mu$s, yielding a quality factor $Q = 2 \cdot f_\mathrm{Rabi} \cdot T_2^\mathrm{Rabi} = 89.3$. Additionally, a Ramsey experiment reveals a dephasing time of \(T_2^{*} = 650.6\)~ns, as shown in Fig.~\ref{fig1}e. In contrast, the Hahn-echo experiment demonstrates a coherence time of \(T_2^{\mathrm{Hahn}} = 30.4~\mu\mathrm{s}\), reflecting the significant low-frequency noise affecting the qubit coherence. More details of the bare qubit are provided in~Supplementary Figure~1. Moreover, we measured the noise spectrum of the bare qubit, which confirms low-frequency noise as the dominant noise source in our system. The results are presented in~Supplementary Figure~2.

\subsection{FM-CCD theory and coherence experiments}
\label{sec_2}
To enhance qubit coherence time and improve gate fidelities, we introduce the CCD scheme \cite{Cai2012,Wang2020}, which employs a driving field with two theoretically equivalent modulation types: amplitude modulation (AM) and frequency modulation (FM). In practice, we adopt the FM scheme, given that the frequency stability of an arbitrary waveform generator (AWG) is better than its power stability\cite{Kuno2026}.

\begin{figure}[H]
\includegraphics[width=1\textwidth]{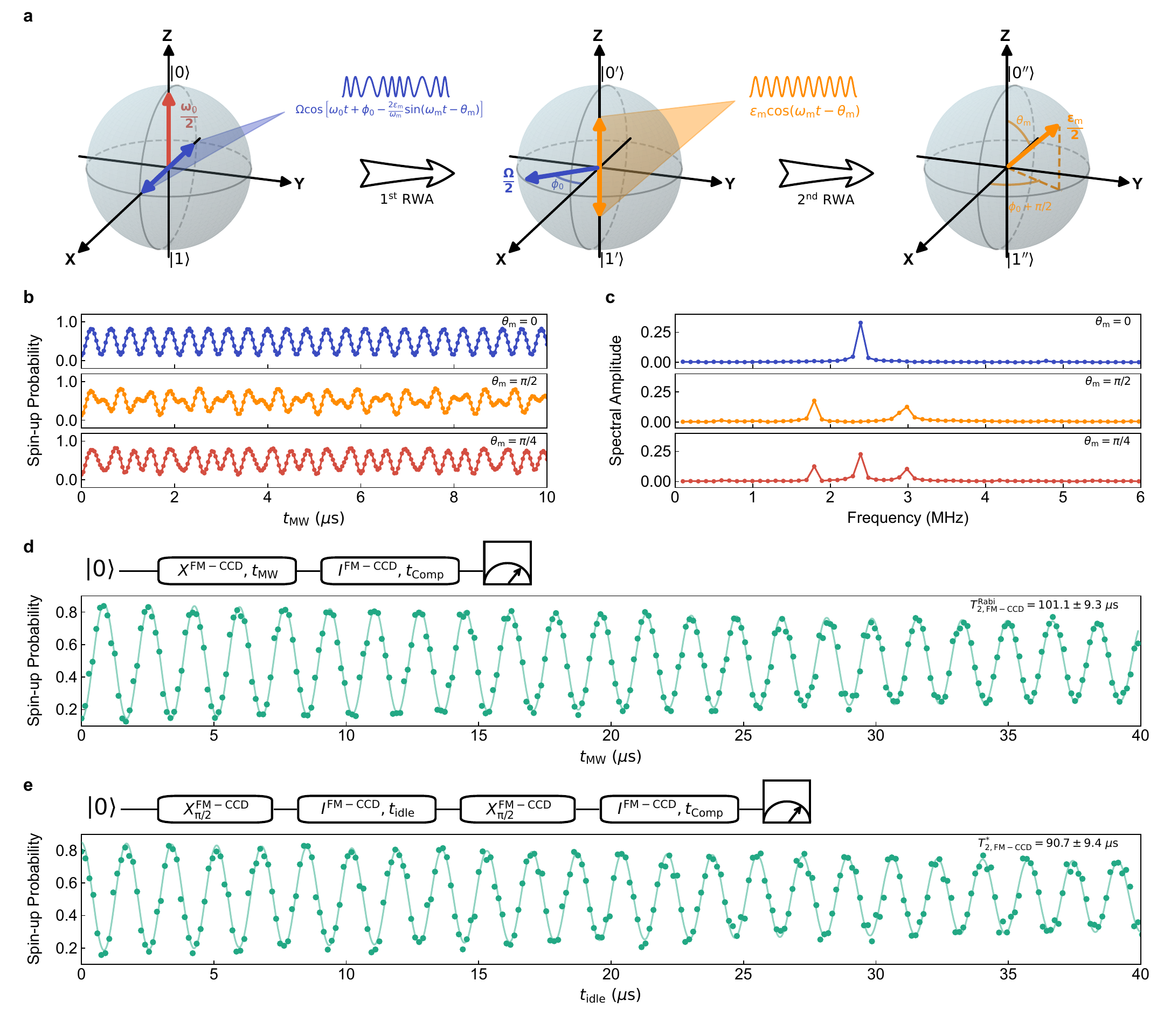}%
\caption{\textbf{FM-CCD theory and coherence experiments.} 
\textbf{a}. Principle of the FM-CCD method. Single and double arrows denote the static and oscillating fields in each frame, respectively. Through two successive rotating frame transformations, a FM-CCD single qubit is constructed in the second order dressed basis {\small$|0''\rangle$}, {{\small$|1''\rangle$}}, tunable via parameters: $\epsilon_m$, $\phi_m$, $\theta_m$.
\textbf{b}. Rabi oscillation of FM-CCD for three different modulation phases.
\textbf{c}. Fourier spectrum of the oscillations shown in (\textbf{b}). A clear Mollow triplet emerges for $\theta_m=\pi/4$, consisting of a central peak at the bare-qubit Rabi frequency $\omega_m$ and two sidebands at $\omega_m\pm\epsilon_m$. Only the central peak is visible for $\theta_m=0$, whereas only the two sidebands appear for $\theta_m=\pi/2$. 
\textbf{d}. Time-compensated Rabi oscillations of the FM-CCD qubit measured at a Rabi frequency of 0.59 MHz in agreement with the parameter choice $\epsilon_m=\omega_m/4$. The extracted coherence time is $T_{2\text{, FM-CCD}}^{\text{Rabi}} =  101.1 \mu$s. 
\textbf{e}. Ramsey experiment on the FM-CCD qubit. The pulse sequence comprises two $X_{\pi/2}$ gates separated by a variable idle time $t_\mathrm{idle}$, followed by a compensatory idle period to satisfy the readout condition. The fitted dephasing time is $T_{2\text{, FM-CCD}}^{\text{*}}$ = 90.7 $\mu$s.}\label{fig2}
\end{figure}

We begin with the theory of FM-CCD\cite{Cai2012,Wang2020,Kuno2026}. As illustrated in Fig.\,\ref{fig2}a, the FM-CCD Hamiltonian in laboratory frame can be given by:
\begin{equation}
H_{\mathrm{lab}} = \frac{\omega_0}{2} \sigma_z
+ \Omega \cos\left[ \omega_0 t + \phi_0 - \frac{2\epsilon_m}{\omega_m} \sin(\omega_m t - \theta_m) \right] \sigma_x.
\label{eq:lab}
\end{equation}
where $\sigma_i$ ($i\in\{x, y, z\}$) are Pauli matrices, $\omega_0$ is the Larmor frequency. $\Omega$ is the microwave amplitude, which defines the Rabi frequency of the bare qubit, and the microwave frequency is set to $\omega_0$. $\phi_0$ is the phase of the microwave. The next modulation part consists of three parameters: $\epsilon_m$, the amplitude of the modulation part which sets the effective Rabi frequency of the FM-CCD qubit: $\omega_m$, which must be equal to the bare qubit's Rabi frequency $\Omega$; and $\theta_m$, the phase of the modulation part.

We then introduce the first rotating frame defined by {{\small$R_{\mathrm{rot1}} = \exp\left(-i \frac{\omega_0 t - \frac{2\epsilon_m}{\omega_m} \sin(\omega_m t - \theta_m)}{2} \sigma_z\right)$}}. The Hamiltonian in this frame is obtained via the transformation {\small$H_{\mathrm{rot1}} = R_{\mathrm{rot1}}^\dagger H_{\mathrm{lab}} R_{\mathrm{rot1}} - i \dot{R}_{\mathrm{rot1}}^\dagger R_{\mathrm{rot1}}$}, yielding
\begin{equation}
H_{\mathrm{rot1}} = \frac{\Omega}{2} \sigma_{\phi_0} + \epsilon_m \cos(\omega_m t - \theta_m) \sigma_z.
\label{eq:rot1-main}
\end{equation}
where $\sigma_{\phi_0} = \cos\phi_0\,\sigma_x + \sin\phi_0\,\sigma_y$. Under the condition $\omega_0 \gg \omega_m$, we apply the RWA to neglect the counter-rotating terms. Furthermore, by setting $\Omega=\omega_m$, we introduce a second rotating frame about the $\phi_0$ axis, defined by {\small$R_{\mathrm{rot2}} = \exp\left(-i \frac{\omega_m t}{2} \sigma_{\phi_0}\right)$}. Transforming the Hamiltonian accordingly gives the effective Hamiltonian in the second rotating frame:
\begin{equation}
H_{\mathrm{rot2}} = \frac{\epsilon_m}{2} \left( \cos\theta_m\,\sigma_z + \sin\theta_m\,\sigma_{\phi_0+\pi/2} \right).
\label{eq:rot2-main}
\end{equation}
Here, $\sigma_{\phi_0+\pi/2} = \cos\phi_0\,\sigma_y - \sin\phi_0\,\sigma_x$. By appropriately choosing the parameters $\theta_m$ and $\phi_0$, a FM-CCD qubit can be defined in a second-order dressed basis $(|0''\rangle, |1''\rangle)$, while its Rabi frequency is tuned via the parameter $\epsilon_m$.

The relationship between the basis states in the second rotating frame $(|0''\rangle)$ and those in the lab frame $(|0\rangle)$ is given by {\small$|0''\rangle = R_{\mathrm{rot2}}^\dagger R_{\mathrm{rot1}}^\dagger |0\rangle$}. Consequently, readout of the second-order dressed state presents a challenge, as the second transformation {\small$R_{\mathrm{rot2}}^\dagger$} rotates the spin polarization out of the lab frame measurement axis. This can be solved by an ingenious method\cite{Kuno2026}: selecting an appropriate $\epsilon_m$, such that the {\small$R_{\mathrm{rot2}}^\dagger$} evolution completes exactly $2n\pi$ rotations at the gate time $t_C$, i.e., satisfying $\omega_m t_C = 2n\pi$. Typically, we can choose $\epsilon_m = \omega_m/4$, ensuring the $\pi/2$ logic gate of the FM-CCD qubit satisfies the above readout condition while also enabling faster Rabi oscillations. The specific parameter values used in our experiments are summarized in Table~\ref{table1}.

We note that the choice $\epsilon_m = \omega_m/4$ appears to violate the condition $\epsilon_m \ll \omega_m$ typically required for a strict RWA. This would be expected to introduce a coherent error from the counter-rotating terms. However, with this parameter choice, the $2\omega_m$ counter-rotating term itself completes an integer number of rotations $2\omega_m t_C = 4n\pi$ over the gate duration, causing its contribution to integrate approximately to zero. As shown in the following sections, the residual influence of this error is negligible compared to the dominant stochastic noise in the system, and thus has minimal impact on the overall gate fidelity.

We now turn to the experimental realization of the FM-CCD approach. We first characterize the Rabi oscillations of the FM-CCD qubit by applying a continuous microwave drive with FM-CCD modulation, as shown in Fig.\,\ref{fig2}b. In this measurement, the spin-up population oscillates because the qubit rotates about an axis $\sigma_{\phi_0}$ in the second rotating frame that is non-commuting with the measurement basis $\sigma_z$. We select three different modulation phases and analyze their corresponding Fourier spectra (Fig.\,\ref{fig2}b, c). When the parameter $\theta_m$ is set to $\pi/4$, a distinct Mollow triplet emerges in the Fourier spectrum\cite{PhysRev.188.1969,Wang2021}. This triplet comprises three characteristic peaks: a central peak at the normal Rabi frequency $\omega_m$, flanked by two sidebands at frequencies $\omega_m - \epsilon_m$ and $\omega_m + \epsilon_m$. This demonstrates that the FM-CCD approach encodes the qubit in a second-order dressed state  (see methods for more details). Subsequently, we demonstrate Rabi oscillations for the X gate with a time compensation (Fig.\,\ref{fig2}d). The pulse sequence begins with initialization of the qubit in the spin-down state $|1\rangle$, followed by an X gate pulse of duration $t_{\text{MW}}$ and a compensatory idle pulse with modulation phase $-\pi/2$ to fulfill the readout condition. The total pulse duration satisfies the condition $t_C = 2n\pi / \omega_m$. From this measurement, we extract the Rabi coherence time $T_{2\text{, FM-CCD}}^{\text{Rabi}} = 101.1~\mu\text{s}$, which is approximately five times longer than that of the bare qubit, yielding a quality factor $Q = 119.3$. Finally, we perform a Ramsey experiment on the FM-CCD qubit (Fig.\,\ref{fig2}e). The sequence consists of two $X_{\pi/2}$ gate pulses enclosing a variable idle time $t_{\text{idle}}$, followed by a final compensatory idle pulse, analogous to the scheme used in the Rabi oscillation experiment. This yields a coherence time $T_{2\text{, FM-CCD}}^{\text{*}} = 90.7~\mu\text{s}$, more than two orders of magnitude longer than that of the bare qubit.

\subsection{Single-qubit gate fidelity analysis}\label{sec_3}
Following the coherence experiments, we evaluate the single-qubit gate fidelities for both bare and FM-CCD qubits using gate set tomography (GST) with a sequence depth of 8, under the same microwave power conditions. GST is a widely adopted technique for rigorous gate fidelity characterization (see Methods for more detail). Compared to quantum process tomography (QPT), GST offers the key advantage of isolating gate operation errors from state preparation and measurement (SPAM) errors \cite{BlumeKohout2017, Nielsen2021, Xue2022}. Furthermore, relative to randomized benchmarking (RB), which provides a composite fidelity figure, GST enables a detailed analysis of error sources, distinguishing between coherent Hamiltonian errors and incoherent stochastic errors \cite{PRXQuantum.3.020335}. For a single-qubit gate, the Hamiltonian error comprises three components (X, Y, Z), each representing a unitary rotation about the corresponding Pauli axis, with magnitudes indicating the rate of erroneous rotation. The stochastic error similarly consists of three components, each describing dephasing toward the corresponding Pauli axis. In our isotopically purified silicon device, we attribute the stochastic error primarily to charge noise.

\begin{figure}[H]
\includegraphics[width=1\textwidth]{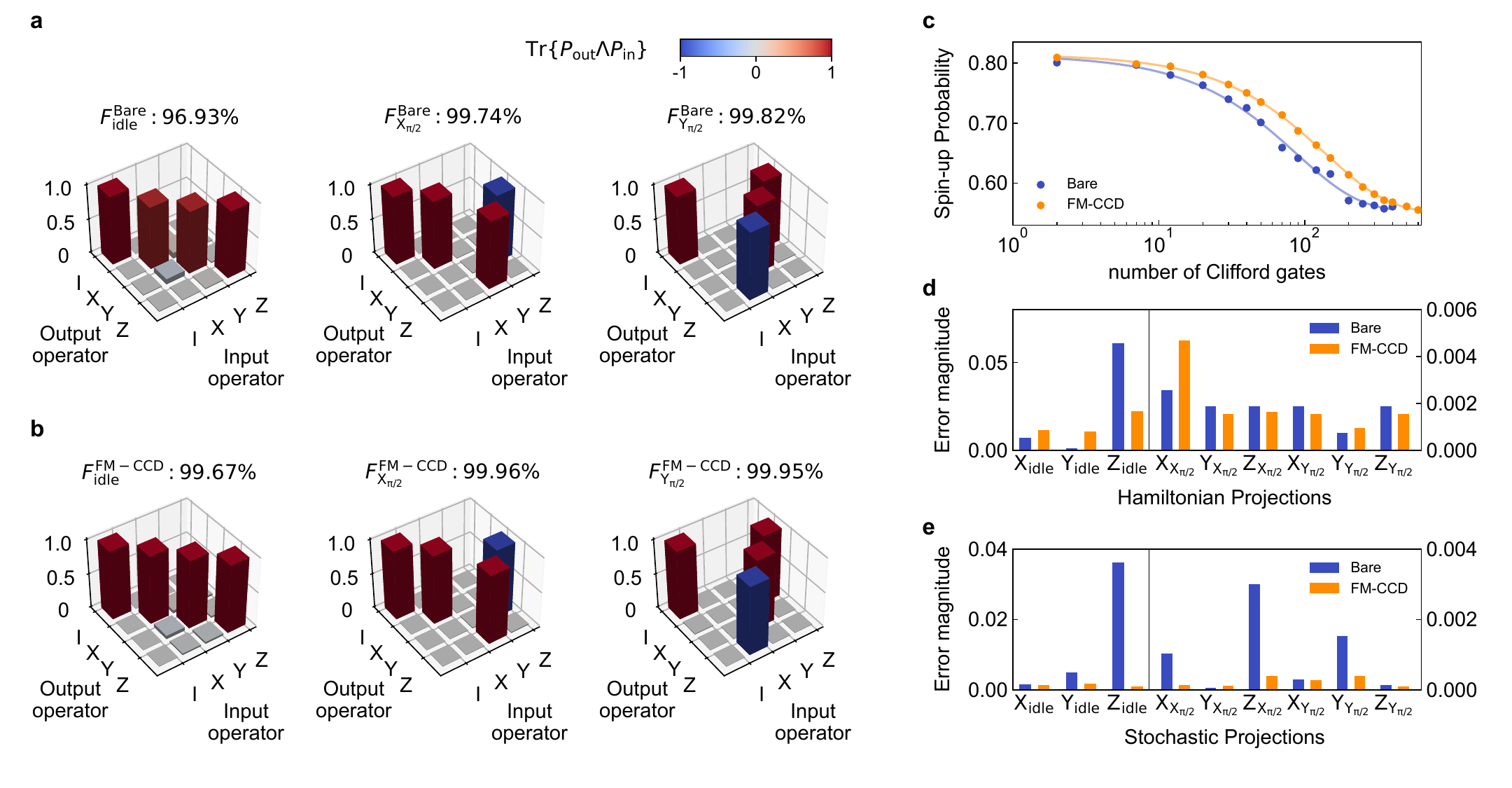}%
\caption{\textbf{Single-qubit gate fidelity analysis.} 
\textbf{a}, \textbf{b}. Pauli transfer matrices (PTMs) and gate fidelities of the idle, $X_{\pi/2}$ and $Y_{\pi/2}$ gates for the bare qubit (\textbf{a}) and the FM CCD qubit (\textbf{b}). Red (blue) bars correspond to ideal values of $+1(-1)$. Pin and Pout denote the input and output Pauli operators, respectively.
\textbf{c}. Randomized benchmarking curves for the bare and FM CCD qubits. The average gate fidelities are $99.69(2)\%$ (bare qubit) and $99.80(1)\%$ (FM-CCD qubit), respectively. Error bars represent the $95\%$ confidence level. 
\textbf{d}, \textbf{e}. Magnitudes of the Hamiltonian (\textbf{d}) and stochastic (\textbf{e}) error components for all Pauli channels (X, Y, Z) of the idle, $X_{\pi/2}$, and $Y_{\pi/2}$ gates. In each panel, the left and right vertical axes correspond to the error magnitudes for the idle gate and for the $X_{\pi/2}$/$Y_{\pi/2}$ gates, respectively.}\label{fig3}
\end{figure}

Fig.\,\ref{fig3}a and b respectively show the Pauli transfer matrices (PTM) for the idle, $X_{\pi/2}$ and $Y_{\pi/2}$ gates of the bare and FM-CCD qubits. Due to its pronounced susceptibility to low-frequency noise, the idle gate fidelity of the bare qubit is poor, falling below $99\%$ (the duration of the idle gate matches that of the $X_{\pi/2}$ and $Y_{\pi/2}$ gates). This result is consistent with the short dephasing time $T_2^*$ of only $650~\mathrm{ns}$ for our bare qubit. Under the corresponding microwave power, the Rabi frequency is $2.36~\mathrm{MHz}$, so a single $X_{\pi/2}$ gate lasts approximately $106~\mathrm{ns}$. Since the GST experiment involves long sequences containing numerous consecutive idle operations, such a sequence accumulates to a total evolution time that quickly approaches or exceeds the $T_2^*$ limit. Over this timescale, the qubit experiences significant dephasing, leading to the observed degradation in idle gate fidelity. In contrast, the FM-CCD qubit exhibits significant improvement. Not only does its idle gate fidelity surpass $99\%$, reaching $99.67\%$ and exceeding the fault-tolerant threshold, but the fidelities of the $X_{\pi/2}$ and $Y_{\pi/2}$ gates are also enhanced, both exceeding $99.9\%$.

For comparison, we also performed randomized benchmarking (RB) experiments
(Fig.~\ref{fig3}c; see Methods for details)\cite{PhysRevA.77.012307}. The average
single-gate fidelities obtained by RB are 99.69(2)\% for the bare qubit and
99.80(1)\% for the FM-CCD qubit, both slightly below the GST values. The two
protocols differ in duration. The deepest GST circuits contain at most
$3+8+3=14$ gates, including both fiducials. At $\omega_m/2\pi=2.36$ MHz, the
maximum microwave-on times are about 1.5 $\mu$s for the bare qubit and
16.1 $\mu$s for the FM-CCD qubit; the latter includes eight idle operations,
each lasting four $\pi/2$-gate durations, and six $\pi/2$ gates. The longest RB
sequences contain up to about 1100 gates, with microwave-on times of about
80 $\mu$s and 480 $\mu$s for the bare and FM-CCD qubits, respectively.
The substantially longer microwave exposure in RB makes it more susceptible
to accumulated heating effects~\cite{Takeda2018,Philips2022,PhysRevX.13.041015,PhysRevApplied.21.014044},
which are treated as negligible in our GST analysis but may contribute to the
lower RB fidelities.

Next, we analyze the error sources using pyGSTi\cite{Nielsen2020}. From the error generator analysis, we extract the nine Hamiltonian error components shown in Fig.~\ref{fig3}d, corresponding to the $X$, $Y$, and $Z$ channels for the idle, $X_{\pi/2}$, and $Y_{\pi/2}$ gates. For certain Hamiltonian error channels, the FM-CCD qubit shows no improvement. Specifically, these are the $X$ component of the $X_{\pi/2}$ gate and the $Y$ component of the $Y_{\pi/2}$ gate. This is a consequence of applying the non-strict rotating-wave approximation (RWA) in the second rotating frame transformation. The RWA holds rigorously only when the FM-CCD Rabi frequency $\epsilon_m$ is much smaller than the bare qubit frequency $\omega_m$. In our experiment, however, we set $\epsilon_m = \omega_m/4$, which inevitably introduces extra coherent Hamiltonian errors. Despite this, Hamiltonian errors contribute to the infidelity only in second order, whereas stochastic errors contribute in first order\cite{Huang2024}. Therefore, based on their respective amplitudes, stochastic errors dominate the total infidelity in our system. This conclusion is corroborated by our theoretical fidelity calculations for both qubits (Fig.\,\ref{fig5}), which indicate that these coherent Hamiltonian errors have only a minor impact on the overall gate fidelity. In contrast, as shown in Fig.\,\ref{fig3}e, the FM-CCD qubit exhibits substantial improvement across all components of stochastic noise. This result clearly demonstrates its enhanced robustness against charge noise, as the FM-CCD modulation effectively decouples the qubit from low-frequency environmental fluctuations.

\begin{figure}[H]
\includegraphics[width=0.48\textwidth]{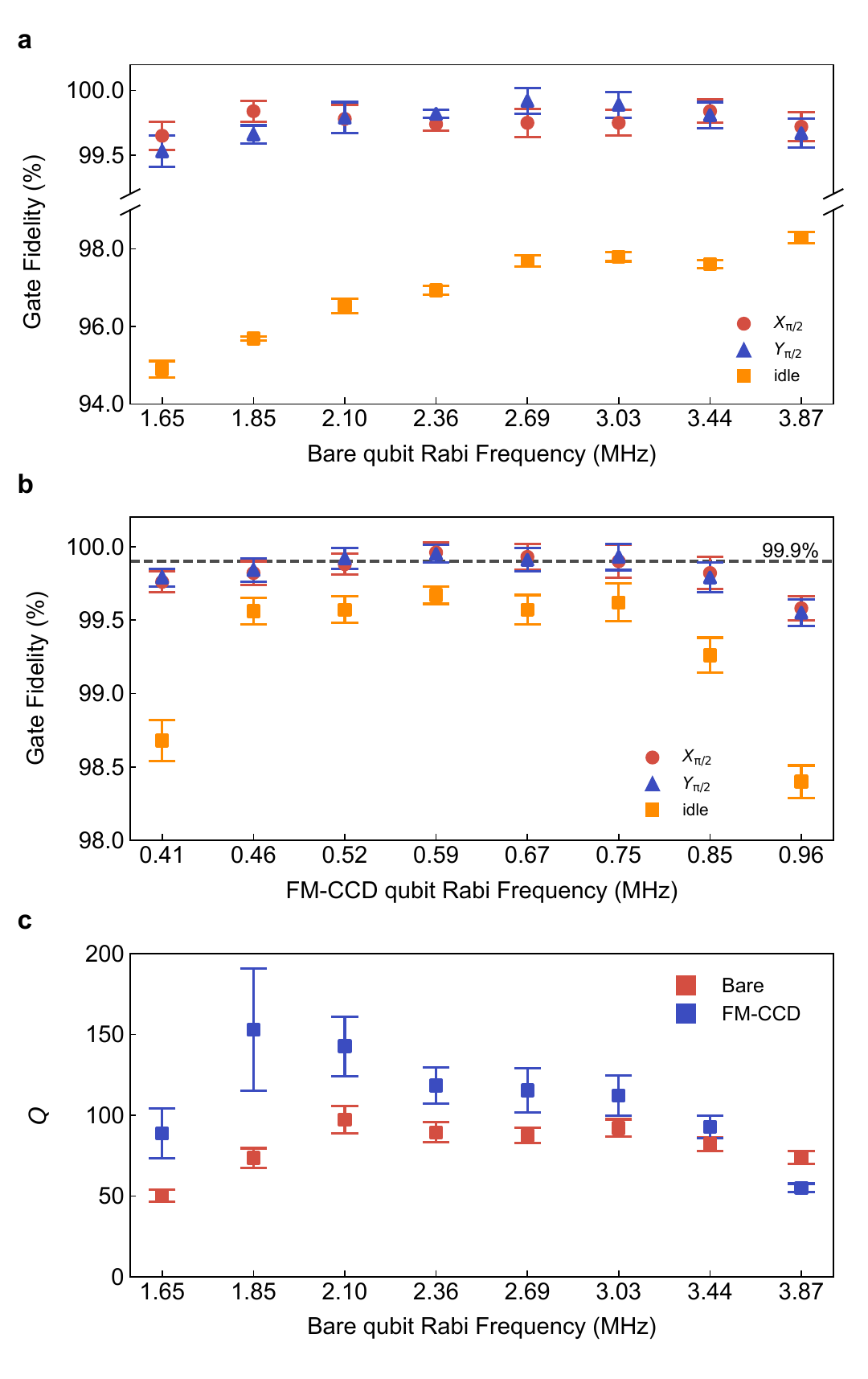}%
\caption{\textbf{Fidelities of bare qubit and FM-CCD qubit.} 
\textbf{a}, \textbf{b}. Gate fidelities of the idle, $X_{\pi/2}$ and $Y_{\pi/2}$ gates for the bare qubit (\textbf{a}) and the FM CCD qubit (\textbf{b}) under different Rabi frequency. The black dotted line denotes the $99.9\%$ fidelity threshold. Error bars represent the $95\%$ confidence level. 
\textbf{c}. the quality factor $Q$ of different Rabi frequency. $Q = 2f_{\text{Rabi}}T_{2\text{Rabi}}$. Error bars represent the $95\%$ confidence level.}\label{fig4}
\end{figure}

To rigorously demonstrate the improvement offered by the FM-CCD qubit over the bare qubit, we characterized the gate fidelity under different Rabi frequencies by varying the applied microwave power (Fig.\,\ref{fig4}). All fidelities were extracted using GST. For the bare qubit (Fig.\,\ref{fig4}a), the fidelities of the $X_{\pi/2}$ and $Y_{\pi/2}$ gates both exceed $99\%$, whereas none of the idle gate fidelities reach this threshold. The highest idle gate fidelity is $98.29\%$, achieved at the maximum Rabi frequency of $3.87$ MHz. This trend is expected, as a faster Rabi frequency directly reduces the idle gate duration. In contrast, for the FM-CCD qubit (Fig.\,\ref{fig4}b), most idle gate fidelities surpass $99\%$, with the exceptions occurring at the slowest and fastest Rabi frequencies. A notable improvement is observed for the $X_{\pi/2}$ and $Y_{\pi/2}$ gates, particularly within an intermediate FM-CCD Rabi frequency band ($0.59$--$0.75$ MHz), where their fidelities exceed $99.9\%$ and show a clear advantage over the bare qubit. The detailed data shown in Fig.\,\ref{fig4} are provided in Supplementary Tables~1 and~2. This optimal performance region aligns with the variation trend of the quality factor $Q$ shown in Fig.\,\ref{fig4}c, representing the trade-off where the benefits of noise suppression are maximized without excessively prolonging the gate time.

\subsection{Theoretical analysis of FM-CCD robustness}\label{sec_4}
To gain deeper insight into the performance gap observed experimentally, we perform a theoretical simulation of gate fidelities for both the bare and FM-CCD qubits under the influence of noise. To characterize the charge noise in the system, we model two primary noise sources present in our system: qubit frequency noise (parameterized by \(\delta\)) and Rabi amplitude noise (parameterized by \(\epsilon\)), both expressed as dimensionless ratios relative to the bare qubit Rabi frequency \(\Omega\). The system Hamiltonian in the laboratory frame can be given by
\begin{equation}
H_{\mathrm{lab}} = \frac{\omega_0 + \delta\Omega}{2} \sigma_z + \Omega(1+\epsilon)
\times \cos\left[\omega_0 t + \phi_0 - \frac{2\epsilon_m}{\omega_m} \sin(\omega_m t - \theta_m) \right] \sigma_x.
\end{equation}

\begin{figure}[H]
\includegraphics[width=1\textwidth]{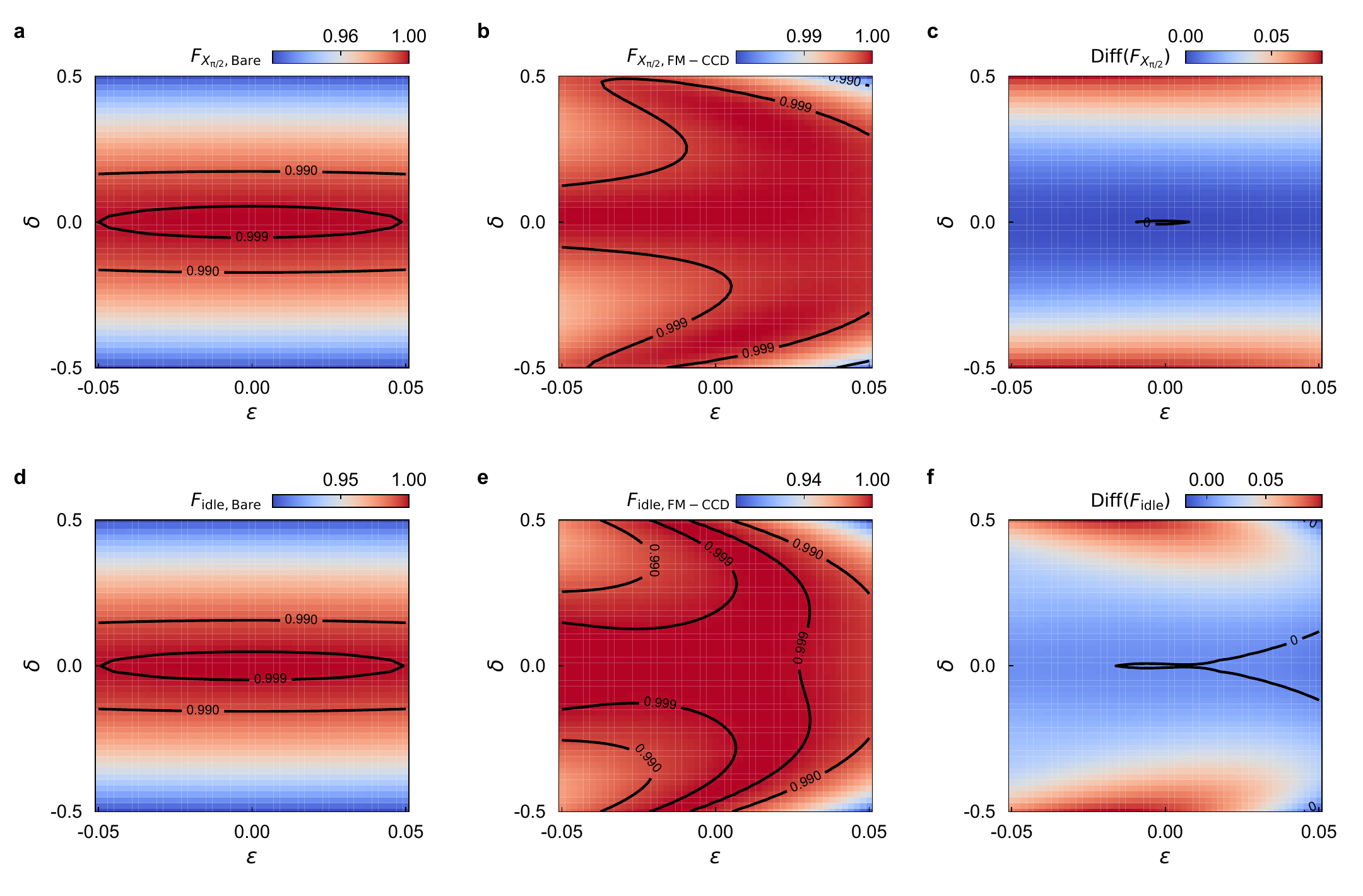}%
\caption{\textbf{Single-qubit gate fidelity simulation.} 
\textbf{a}, \textbf{b}. Simulated gate fidelities of the $X_{\pi/2}$ gate for the bare qubit (\textbf{a}) and the FM CCD qubit (\textbf{b}). The two axes represent the detuning fluctuation ($\delta$) and the Rabi amplitude noise ($\epsilon$). Contour lines for fidelities of 0.99 and 0.999 are indicated in both panels. 
\textbf{c}. Difference in fidelity between the FM-CCD qubit (\textbf{b}) and the bare qubit (\textbf{a}). The 0 contour line is shown. 
\textbf{d}, \textbf{e}. Corresponding idle gate fidelities for the bare qubit (\textbf{d}) and FM-CCD qubit (\textbf{e}). 
\textbf{f} Corresponding fidelity difference between \textbf{e} and \textbf{d}. For the bare qubit, the idle gate and the $X_{\pi/2}$ gate have the same duration. While, for the FM-CCD qubit, the idle gate duration is four times longer than that of the $X_{\pi/2}$ gate.}\label{fig5}
\end{figure}

Using this noisy Hamiltonian, we compute the gate fidelities for
$\delta\in[-0.5,0.5]$ and $\epsilon\in[-0.05,0.05]$ (see Methods).
The detuning range covers the typical fluctuation scale
$\delta_{\mathrm{rms}}\simeq0.15$ inferred from the measured $T_2^*$.
The amplitude error range $|\epsilon|\leq5\%$ extends to about ten times the
reference noise scale of $0.5\%$, estimated from $T_2^{\mathrm{Rabi}}$ within
the quasistatic noise model in Ref.~\cite{Liao2026CCD}. The fidelities of the $X_{\pi/2}$ gate for the bare and FM-CCD qubits are presented in Fig.\,\ref{fig5}a and b, respectively. To visualize the performance enhancement, their difference is plotted in Fig.\,\ref{fig5}c, which shows that the FM-CCD qubit consistently outperforms the bare qubit across almost the entire parameter space. Within $|\delta|\leq0.15$, the $X_{\pi/2}$ gate fidelity for the FM-CCD
qubit consistently exceeds 99.9\%, exhibiting strong resilience against both
detuning fluctuations and Rabi amplitude noise. A similar improvement is observed for the idle gate (Fig.\,\ref{fig5}d-f). However, the region of very high fidelity (e.g., \(>99.9\%\)) is notably smaller for the idle gate than for the $X_{\pi/2}$ gate. This is because, under the same modulation amplitude $\epsilon_\mathrm{m}$, the idle gate duration of FM-CCD is four times longer than that of the $X_{\pi/2}$ gate, making it more prone to error accumulation. This observation is consistent with our experimental GST results (Fig.~\ref{fig3}), where the idle gate fidelity, although improved, does not reach the $99.9\%$ level achieved by the $X_{\pi/2}$ gate. Increasing the modulation amplitude $\epsilon_\mathrm{m}$ shortens the idle gate, but the potential reduction in accumulated error must be balanced against counter-rotating effects and reduced noise protection.

These results demonstrate that the FM-CCD qubit offers significantly enhanced robustness against low-frequency charge noise compared to the bare qubit. To further benchmark its performance, we have also computed the gate fidelities for a dressed qubit realized via frequency modulation (the approach used in Ref.~\cite{Tsoukalas2026}), with the corresponding data provided in Supplementary Figure~3. The calculations show that this dressed qubit suffers from poor resilience to Rabi amplitude noise, which stands in sharp contrast to the dual protection against both detuning fluctuations and amplitude noise exhibited by the FM-CCD qubit. Consequently, over almost the entire parameter space examined, the FM-CCD qubit achieves superior gate fidelities, underscoring its comprehensive advantage for high-fidelity operation. 

\subsection{Integration of the FM-CCD scheme with two-qubit gates}\label{sec_5}
In this section, we present a theoretical framework that combines the FM-CCD qubit with bare two-qubit operations, enabling the FM-CCD scheme to be effectively utilized in large-scale quantum algorithms. The key point is that, in contrast to the bare-qubit description, we introduce a second rotating-frame transformation \(R_{\mathrm{rot2}} = \exp\!\bigl(-i \frac{\omega_m t}{2} \sigma_{\phi_0}\bigr)\) to analyze the FM-CCD qubit.

For a two-qubit system, the joint rotating frame of the bare qubits is given by
\begin{equation}
R_{\mathrm{bare}} = \exp\!\Bigl( -i \frac{\omega_1 t + \phi_{01}}{2} \, \sigma_z \otimes I \Bigr)
\times \exp\!\Bigl( -i \frac{\omega_2 t + \phi_{02}}{2} \, I \otimes \sigma_z \Bigr).
\end{equation}
For the FM-CCD qubit, the first rotating-frame transformation in the two-qubit system reads
\begin{equation}
R_{\mathrm{rot1-CCD}} = \exp\!\Bigl( -i \frac{\omega_1 t + \phi_{01} - 2\epsilon_m/\omega_m}{2} \, \sigma_z \otimes I \Bigr)
\times \exp\!\Bigl( -i \frac{\omega_2 t + \phi_{02} - 2\epsilon_m/\omega_m}{2} \, I \otimes \sigma_z \Bigr).
\end{equation}
In the above, we have set \(\theta_m = \pi/2\) appropriate for the \(X\) and \(Y\) gates of the FM-CCD qubit. The two rotating frames differ merely by a constant phase offset around the \(z\) axis, which implies that any two-qubit operation performs identically in the first rotating frame of the FM-CCD scheme as it would for bare qubits. The second rotating frame of the FM-CCD qubit is then introduced as
\begin{equation}
R_{\mathrm{rot2-CCD}} = \exp\!\Bigl( -i \frac{\omega_m t}{2} \, \sigma_{\phi_0} \otimes I \Bigr)
\times \exp\!\Bigl( -i \frac{\omega_m t}{2} \, I \otimes \sigma_{\phi_0} \Bigr).
\end{equation}
Taking this frame as the reference, any bare two-qubit operation will accumulate an extra phase about the \(\sigma_{\phi_0}\) axis of each individual qubit. Therefore, this phase accumulation can be addressed on each individual single-qubit.

The most straightforward approach to eliminate the influence of the second rotating-frame transformation is to carefully adjust the control time of the two-qubit operation. Specifically, this time is set to match exactly the \(2\pi\) rotation period of the single-qubit operation, i.e., \(T_{\text{two-qubit}} = 2\pi/\omega_m\), and the single-qubit Rabi frequencies of the two corresponding qubits are set to be equal. Under these conditions, the phase accumulated from the second rotating-frame transformation cancels out, thereby allowing the FM-CCD single-qubit scheme to be directly combined with two-qubit operations.

However, this condition is quite restrictive. Taking the CZ gate as an example, its speed depends on the exchange interaction \(J\): a faster two-qubit gate yields better performance. In practice, two-qubit gates are usually much faster than single-qubit gates\cite{Huang2024,Xue2022}---let alone the FM-CCD single-qubit gate, which is four times slower than the bare qubit. Therefore, satisfying the above condition may be generally impractical. We thus adopt a second approach: compensating the phase accumulated during the two-qubit operation. We begin in the first rotating frame, where the FM-CCD Hamiltonian is given by \(H_{\mathrm{rot1}} = \frac{\Omega}{2} \sigma_{\phi_0} + \epsilon_m \cos(\omega_m t - \theta_m) \sigma_z\). To analyze the FM-CCD qubit we introduce the second rotating frame via \(R_{\mathrm{rot2}} = \exp\!\bigl(-i \frac{\omega_m t}{2} \sigma_{\phi_0}\bigr)\). In this frame, any bare qubit operation lasting a time \(T_{\text{two-qubit}}\) accumulates an extra phase \(\omega_m T_{\text{two-qubit}}\) around the \(\sigma_{\phi_0}\) axis. By relabeling the Pauli operators as \(\sigma_{\phi_0} \to \sigma'_z\) and \(\sigma_z \to \sigma'_x\), the first rotating-frame Hamiltonian takes the form \(H_{\mathrm{rot1}} = \frac{\Omega}{2} \sigma'_z + \epsilon_m \cos(\omega_m t - \theta_m) \sigma'_x\), which resembles the Hamiltonian of a bare single-qubit. In this representation, the extra phase accumulation around the original \(\sigma_{\phi_0}\) axis is equivalent to an unwanted rotation by \(-\omega_m T_{\text{two-qubit}}\) around the \(\sigma'_z\) axis. This can be canceled using virtual-Z gate techniques\cite{PhysRevA.96.022330}.Thus, we adopt a second approach: after each bare two-qubit operation, the modulation phase $\theta_m$ of the immediately following FM-CCD single‑qubit gate is augmented by the accumulated phase $\omega_m T_{\text{two-qubit}}$. The corresponding laboratory-frame Hamiltonian of the FM-CCD single-qubit gate then becomes
\begin{equation}
H_{\mathrm{lab}} = \frac{\omega_0}{2} \sigma_z + \Omega \cos\biggl[ \omega_0 t + \phi_0
- \frac{2\epsilon_m}{\omega_m} \sin(\omega_m t - \theta_m - \omega_m T_{\text{two-qubit}}) \biggr] \sigma_x .
\label{eq:lab5}
\end{equation}
In addition, as in the first approach, the Rabi frequencies of the two single‑qubit gates must be set equal. The theoretical verification of this method is provided in the Methods section. It confirms the validity of our strategy and demonstrates that the FM‑CCD scheme can be effectively employed in large-scale quantum algorithms.

Alongside the phase compensation above, parallel operations such as
$X_{\pi/2}\otimes I$ require matched idle and gate durations. In the effective
model, this is achieved with $\epsilon_{m,\mathrm{idle}}=4\epsilon_{m,\mathrm{gate}}$
and $\omega_m t=2n\pi$ with integer $n$. Ref.~\cite{Liao2026CCD} demonstrates such
matching using CM-CCD and reports the gate fidelities; FM-CCD implementations
must also account for counter-rotating terms. The modulation amplitudes must
therefore balance idle protection, driven-gate errors and the common layer duration.

\section{Discussion}
In this work, we demonstrate high-fidelity single-qubit control in a SiMOS double quantum dot using the FM-CCD scheme. This approach provides intrinsic noise robustness, dramatically improving both coherence and gate fidelities. Experimental results confirm a marked suppression of low-frequency noise: the idle gate fidelity exceeds the fault-tolerance threshold, while the fidelities of the $X_{\pi/2}$ and $Y_{\pi/2}$ gates both surpass $99.9\%$. These experimental findings are corroborated by theoretical calculations. Furthermore, we introduce a method to integrate the FM-CCD single-qubit gate with bare two-qubit operations. Collectively, these results establish the FM-CCD qubit as a promising building block for future large-scale quantum computation.

Looking forward, two key challenges warrant further investigation. First, while the RWA-induced error is small, it remains non-negligible. A combination of AM and FM could, in principle, eliminate the counter-rotating terms and mitigate this error\cite{https://doi.org/10.48550/arxiv.2601.11245}. Second, leveraging the FM-CCD scheme, we anticipate that the idle-gate infidelity bottleneck in large-scale quantum computation can be substantially mitigated (e.g., the improvement of the fidelity of IX gate and XI gate). A dedicated two-qubit experiment is warranted to validate this expectation.

\section{Methods}

\subsection{Experimental setup}\label{app:setup}
The experimental device is placed in a dilution refrigerator with a base temperature of approximately $20\,\mathrm{mK}$. Readout and initialization are performed using a two-stage pulse generated by an arbitrary waveform generator (Tektronix AWG5204) at $5\,\mathrm{MHz}$ clock rate. The DC gate voltage and this pulse are combined at room temperature using an analog summing amplifier (SRS SIM980); the combined signal is then connected to the DC port of a commercial bias tee (Anritsu K251). The microwave signal for EDSR control is generated by a vector signal generator (Keysight E8267D) with its I/Q modulation input driven by the pulse from a separate arbitrary waveform generator (Tektronix AWG5208) at $2\,\mathrm{GHz}$ clock rate. The microwave transmission line incorporates a series of attenuators ($-10\,\mathrm{dB}$ at room temperature, $-6\,\mathrm{dB}$ at $4\,\mathrm{K}$, and $-10\,\mathrm{dB}$ at $20\,\mathrm{mK}$) before connecting to the RF input of the same bias tee. The combined output of the bias tee is then applied to gate P2. Charge sensing for spin-state readout is achieved by monitoring the current through a single-electron transistor (SET). The SET output voltage is first converted into a current signal via an IV converter (DLPCA-200). This current is then filtered (SIM 965), amplified by a room-temperature amplifier (SIM 910), and finally digitized using a PCI-based waveform digitizer (AlazarTech ATS9440) at a sampling rate of $100\,\mathrm{kSa/s}$. To ensure precise timing, the AWG5204 outputs the manipulation pulses, and its marker outputs trigger the digitizer and the I/Q modulation signals. All instruments are synchronized using a $10\,\mathrm{MHz}$ reference clock from a microwave vector source (Keysight N5173B), which is distributed in series to the AWGs and microwave sources. A more detailed experimental setup diagram is provided in~Supplementary Figure~4.

\subsection{Randomized benchmarking}\label{RB}
We employ standard randomized benchmarking (RB) to characterize the average gate fidelity of bare qubit and FM-CCD. The Clifford sequence length varies from $2$ to $400$ for the bare qubit and up to $600$ for the FM-CCD qubit, with $100$ random sequences generated for each length. Each sequence concludes with a recovery gate designed to return the qubit to the spin-up state. Experimentally, the idle gate is implemented as a zero-amplitude pulse with the same duration as an $X_{\pi/2}$ gate for the bare qubit, while for the FM-CCD qubit it requires a fourfold-longer duration (see Table~\ref{table1}). For each random sequence, single-shot measurement is repeated $1,500$ times to estimate the spin-up probability. The resulting data are fitted to the exponential decay model $P_0 = A p_c^N + B$, where $p_c$ is the depolarizing parameter per Clifford gate, $A$ and $B$ absorb SPAM errors, and $N$ is the number of Clifford operations. The average infidelity per Clifford gate is given by $r_c = (1-p_c)/2$. Given that there are on average $1.875$ generators per the standard Clifford composition, the average gate fidelity is calculated as $F_{\text{average}} = 1 - r_c/1.875$.

\subsection{Gate set tomography}
We implement gate set tomography (GST) using the standard single-qubit gate set $\{I, X_{\pi/2}, Y_{\pi/2}\}$. State preparation and measurement are performed with six fiducial sequences: $\{\text{null},\allowbreak X_{\pi/2},\allowbreak Y_{\pi/2},\allowbreak X_{\pi/2} X_{\pi/2},\allowbreak X_{\pi/2} X_{\pi/2} X_{\pi/2},\allowbreak Y_{\pi/2} Y_{\pi/2} Y_{\pi/2}\}$. The null operation imposes no waiting time unlike the idle gate. And they are interleaved with five germs---$\{\text{null}, X_{\pi/2}, Y_{\pi/2}, X_{\pi/2} Y_{\pi/2}, X_{\pi/2} X_{\pi/2} Y_{\pi/2}\}$---raised to powers up to a maximum depth of $L=8$, yielding a total of $448$ distinct sequences. For each sequence, the spin-up probability is obtained by averaging over $1,500$ single-shot measurements. Using the Python package pyGSTi, we reconstruct the gate set and extract the corresponding process matrices and fidelities, as presented in Fig.\,\ref{fig3} and Fig.\,\ref{fig4} of the main text.

\subsection{Mollow triplet}
In the main text, we derive the Hamiltonian in the second rotating frame:
\begin{equation}
H_{\mathrm{rot2}} = \frac{\epsilon_m}{2} \left( \cos(\theta_m) \sigma_z + \sin(\theta_m) \sigma_{\phi_0+\pi/2} \right).
\label{eq:rot2}
\end{equation}
The corresponding evolution operator in the laboratory frame is obtained by applying the two reverse rotations, $R_{\mathrm{rot1}}$ and $R_{\mathrm{rot2}}$:
\begin{equation}
\begin{aligned}
|\psi(t)\rangle &= \exp\left(-i H_{\mathrm{rot2}} t\right) |0''\rangle \\
&= \exp\left(-i H_{\mathrm{rot2}} t\right) R_{\mathrm{rot2}}^\dagger R_{\mathrm{rot1}}^\dagger |0\rangle.
\end{aligned}
\label{eq:psi}
\end{equation}
The population of spin-up $|1\rangle$ is then calculated by: $P(t) = |\langle 1 | \psi(t) \rangle|^2$. Setting $\theta_m = \pi/4$, the result expression yields an oscillation comprising three frequency components: $\omega_m$, $\omega_m - \epsilon_m$ and $\omega_m + \epsilon_m$, which constitute the Mollow triplet.

\subsection{Theoretical calculation of the FM-CCD qubit’s fidelity}
This section presents the theoretical framework for evaluating the gate fidelity of the FM-CCD qubit under realistic noise conditions. As shown in the “Theoretical analysis of FM-CCD robustness” section, the laboratory-frame Hamiltonian can therefore be expressed as
\begin{equation}
H_{\mathrm{lab}} = \frac{\omega_0 + \delta\Omega}{2} \sigma_z + \Omega(1+\epsilon)
\times \cos\left[\omega_0 t + \phi_0 - \frac{2\epsilon_m}{\omega_m} \sin(\omega_m t - \theta_m) \right] \sigma_x.
\end{equation}

We subsequently apply the same two rotating-frame transformations as described in the “FM-CCD theory and coherence experiments” section. The first transformation, defined by $R_{\mathrm{rot1}} = \exp\left(-i \frac{\omega_0 t - \frac{2\epsilon_m}{\omega_m} \sin(\omega_m t - \theta_m)}{2} \sigma_z\right)$, yields the Hamiltonian:
\begin{equation}
H_{\mathrm{rot1}} = \frac{\delta\Omega}{2} \sigma_z + \frac{\Omega}{2}(1+\epsilon) \sigma_{\phi_0} + \epsilon_m \cos(\omega_m t - \theta_m) \sigma_z.
\label{eq:rot1}
\end{equation}
where $\sigma_{\phi_0} = \cos\phi_0\,\sigma_x + \sin\phi_0\,\sigma_y$. As Eq.\,(\ref{eq:rot1}) shows, the qubit frequency error term ($\sigma_z $) is perpendicular to the Rabi driving field axis ($\sigma_{\phi_0}$). The fast Rabi rotation averages out the qubit frequency noise over each cycle, effectively suppressing its influence on the qubit evolution. 

We then apply the second transformation, $R_{\mathrm{rot2}} = \exp\left(-i \frac{\omega_m t}{2} \sigma_{\phi_0}\right)$,  leading to the effective Hamiltonian in the second rotating frame:
\begin{equation}
\begin{aligned}
H_{\mathrm{rot2}} &= \frac{\delta\Omega}{2} \left( \cos(\omega_m t) \sigma_z + \sin(\omega_m t) \sigma_{\phi_0+\pi/2} \right) + \frac{\epsilon\Omega}{2} \sigma_{\phi_0} \\
&\quad {}+ \frac{\epsilon_m}{2} \left( \cos\theta_m\,\sigma_z + \sin\theta_m\,\sigma_{\phi_0+\pi/2} \right) \\
&\quad {}+ \frac{\epsilon_m}{2} \left( \cos(2\omega_m t - \theta_m) \sigma_z + \sin(2\omega_m t - \theta_m) \sigma_{\phi_0+\pi/2} \right).
\end{aligned}
\end{equation}
with $\sigma_{\phi_0+\pi/2} = \cos\phi_0\,\sigma_y - \sin\phi_0\,\sigma_x$. In this rotating frame, the Rabi amplitude noise term (\(\sigma_{\phi_0}\)) appears along an axis perpendicular to the CCD axis (\(\sigma_{\phi_0+\pi/2}\)), which similarly leads to its suppression. Consequently, the CCD scheme effectively mitigates both qubit frequency noise and Rabi amplitude noise. In contrast to the “FM-CCD theory and coherence experiments” section, we retain all counter-rotating terms in this derivation to fully evaluate their influence on the gate fidelity.

Then, the single-gate operation $U_{\mathrm{exp}}$ is modeled by numerically evaluating the Hamiltonian's time evolution $H_{\mathrm{rot2}}$: 
\begin{equation}
U_{\mathrm{exp}} = \exp\left[ -i \int_{0}^{t} H_{\mathrm{rot2}}(t) \, dt \right].
\label{eq:Uexp}
\end{equation}
The process error matrix $E$ is obtained by comparing this result to the ideal evolution operator $U_{\mathrm{ideal}}$, i.e., $E = U_{\mathrm{exp}} U_{\mathrm{ideal}}^{-1}$. Finally, the average gate fidelity is calculated using the standard relation\cite{RimbachRuss2023}:
\begin{equation}
F_{\mathrm{gate}} = \frac{|\operatorname{Tr}(E)|^2 + d}{d(d+1)}.
\label{eq:fgate}
\end{equation}
where $d=2$ is the dimension of the single-qubit Hilbert space.

\subsection{Combination with the two-qubit operation}
We consider a sequence where two FM-CCD single-qubit gates are separated by a two-qubit gate of duration \(T_{\text{two-qubit}}\). Following the theory described in the main text, the Hamiltonian of the second FM-CCD single-qubit gate must be set as
\begin{equation}
H'_{\mathrm{lab}} = \frac{\omega_0}{2} \sigma_z + \Omega \cos\biggl[ \omega_0 t + \phi_0
- \frac{2\epsilon_m}{\omega_m} \sin(\omega_m t - \theta_m - \omega_m T_{\text{two-qubit}}) \biggr] \sigma_x .
\end{equation}
During the two-qubit gate, both qubits accumulate a phase \(\omega_m T_{\text{two-qubit}}\), which modifies their rotating-frame transformations to
\begin{align}
R'_{\mathrm{rot1}} &= \exp\!\Bigl[-\frac{i}{2}\Bigl(\omega_0t
- \frac{2\epsilon_m}{\omega_m}\sin(\omega_mt-\theta_m-\omega_mT_{\text{two-qubit}})\Bigr)\sigma_z\Bigr],\\
R'_{\mathrm{rot2}} &= \exp\!\left(-i \frac{\omega_m t - \omega_m T_{\text{two-qubit}}}{2} \sigma_{\phi_0}\right).
\end{align}
These two new rotating-frame transformations after the bare two-qubit gate are coincident with the original ones (\(R_{\mathrm{rot1}}\) and \(R_{\mathrm{rot2}}\)) defined before the gate. Substituting \(H'_{\mathrm{lab}}\) into these new transformations, we obtain the Hamiltonian in the new second rotating frame as
\begin{equation}
H'_{\mathrm{rot2}} = \frac{\epsilon_m}{2} \bigl( \cos\theta_m\,\sigma_z + \sin\theta_m\,\sigma_{\phi_0+\pi/2} \bigr).
\end{equation}
This Hamiltonian is identical to that of a standard FM-CCD single-qubit gate, confirming the validity of our compensation approach.

\section*{Data Availability}
All data generated or analysed during this study are included in this published article and its supplementary information files.

\section*{Code Availability}
The underlying code for this study is not publicly available but may be made available to qualified researchers on reasonable request from the corresponding author.

\section*{Acknowledgements}
This work was partially carried out at the USTC Center for Micro and Nanoscale Research and Fabrication.

\section*{Funding}
This work was supported by the National Natural Science Foundation of China (Grants No. 12474490, 62404248 and 12574552), Quantum Science and Technology-National Science and Technology Major Project (Grant No.2021ZD0302300). The funder played no role in study design, data collection, analysis and interpretation of data, or the writing of this manuscript. 

\section*{Author Contributions}
W.-Z.~L. and A.-R.~L. designed the experiment. W.-Z.~L. performed the experiment, analyzed the data, and wrote the manuscript. The results were discussed by W.-Z.~L., A.-R.~L., J.-L.~W., S.-K.~Z., C.~W., Y.-F.~L., and Y.~J.. N.~C. contributed to the measurement setup. Z.-Z.~K. and G.-L.~W. supplied the SiMOS heterostructure. R.-L.~M. designed and fabricated the device. A.-R.~L. and J.-L.~W. performed theoretical simulations. H.-O.~L. and G.~C. advised on experiments. H.-O.~L. and G.-P.~G. supervised the project.

\section*{Competing Interests}
The authors declare no competing financial or non-financial interests.

\bibliographystyle{naturemag}
\bibliography{References}

@article{PhysRevA.57.120,
  title = {Quantum computation with quantum dots},
  author = {Loss, Daniel and DiVincenzo, David P.},
  journal = {Phys. Rev. A},
  volume = {57},
  issue = {1},
  pages = {120--126},
  numpages = {0},
  year = {1998},
  month = {Jan},
  publisher = {American Physical Society},
  url = {https://link.aps.org/doi/10.1103/PhysRevA.57.120}
}

@article{10.1093/nsr/nwy153,
    author = {Zhang, Xin and Li, Hai-Ou and Cao, Gang and Xiao, Ming and Guo, Guang-Can and Guo, Guo-Ping},
    title = {Semiconductor quantum computation},
    journal = {Natl. Sci. Rev.},
    volume = {6},
    number = {1},
    pages = {32-54},
    year = {2018},
    month = {12},
    issn = {2095-5138},
    url = {https://doi.org/10.1093/nsr/nwy153},
}

@article{Stano2022,
  title = {Review of performance metrics of spin qubits in gated semiconducting nanostructures},
  volume = {4},
  ISSN = {2522-5820},
  url = {http://dx.doi.org/10.1038/s42254-022-00484-w},
  number = {10},
  journal = {Nat. Rev. Phys.},
  publisher = {Springer Science and Business Media LLC},
  author = {Stano,  Peter and Loss,  Daniel},
  year = {2022},
  month = aug,
  pages = {672–688}
}

@article{PhysRevA.86.032324,
  title = {Surface codes: Towards practical large-scale quantum computation},
  author = {Fowler, Austin G. and Mariantoni, Matteo and Martinis, John M. and Cleland, Andrew N.},
  journal = {Phys. Rev. A},
  volume = {86},
  issue = {3},
  pages = {032324},
  numpages = {48},
  year = {2012},
  month = {Sep},
  publisher = {American Physical Society},
  url = {https://link.aps.org/doi/10.1103/PhysRevA.86.032324}
}

@article{Veldhorst2014,
  title = {An addressable quantum dot qubit with fault-tolerant control-fidelity},
  volume = {9},
  ISSN = {1748-3395},
  url = {http://dx.doi.org/10.1038/nnano.2014.216},
  number = {12},
  journal = {Nat. Nanotechnol.},
  publisher = {Springer Science and Business Media LLC},
  author = {Veldhorst,  M. and Hwang,  J. C. C. and Yang,  C. H. and Leenstra,  A. W. and de Ronde,  B. and Dehollain,  J. P. and Muhonen,  J. T. and Hudson,  F. E. and Itoh,  K. M. and Morello,  A. and Dzurak,  A. S.},
  year = {2014},
  month = oct,
  pages = {981–985}
}

@article{Yoneda2017,
  title = {A quantum-dot spin qubit with coherence limited by charge noise and fidelity higher than 99.9\%},
  volume = {13},
  ISSN = {1748-3395},
  url = {http://dx.doi.org/10.1038/s41565-017-0014-x},
  number = {2},
  journal = {Nat. Nanotechnol.},
  publisher = {Springer Science and Business Media LLC},
  author = {Yoneda,  Jun and Takeda,  Kenta and Otsuka,  Tomohiro and Nakajima,  Takashi and Delbecq,  Matthieu R. and Allison,  Giles and Honda,  Takumu and Kodera,  Tetsuo and Oda,  Shunri and Hoshi,  Yusuke and Usami,  Noritaka and Itoh,  Kohei M. and Tarucha,  Seigo},
  year = {2017},
  month = dec,
  pages = {102–106}
}

@article{Yang2019,
  title = {Silicon qubit fidelities approaching incoherent noise limits via pulse engineering},
  volume = {2},
  ISSN = {2520-1131},
  url = {http://dx.doi.org/10.1038/s41928-019-0234-1},
  number = {4},
  journal = {Nat. Electron.},
  publisher = {Springer Science and Business Media LLC},
  author = {Yang,  C. H. and Chan,  K. W. and Harper,  R. and Huang,  W. and Evans,  T. and Hwang,  J. C. C. and Hensen,  B. and Laucht,  A. and Tanttu,  T. and Hudson,  F. E. and Flammia,  S. T. and Itoh,  K. M. and Morello,  A. and Bartlett,  S. D. and Dzurak,  A. S.},
  year = {2019},
  month = apr,
  pages = {151–158}
}

@article{Zhou2025,
  title = {High-fidelity geometric quantum gates exceeding 99.9\% in germanium quantum dots},
  volume = {16},
  ISSN = {2041-1723},
  url = {http://dx.doi.org/10.1038/s41467-025-63241-4},
  number = {1},
  journal = {Nat. Commun.},
  publisher = {Springer Science and Business Media LLC},
  author = {Zhou,  Yu-Chen and Ma,  Rong-Long and Kong,  Zhenzhen and Li,  Ao-Ran and Zhang,  Chengxian and Zhang,  Xin and Liu,  Yang and Jiang,  Hao-Tian and Wu,  Zhi-Tao and Wang,  Gui-Lei and Cao,  Gang and Guo,  Guang-Can and Li,  Hai-Ou and Guo,  Guo-Ping},
  year = {2025},
  month = aug 
}

@article{Lawrie2023,
  title = {Simultaneous single-qubit driving of semiconductor spin qubits at the fault-tolerant threshold},
  volume = {14},
  ISSN = {2041-1723},
  url = {http://dx.doi.org/10.1038/s41467-023-39334-3},
  number = {1},
  journal = {Nat. Commun.},
  publisher = {Springer Science and Business Media LLC},
  author = {Lawrie,  W. I. L. and Rimbach-Russ,  M. and Riggelen,  F. van and Hendrickx,  N. W. and Snoo,  S. L. de and Sammak,  A. and Scappucci,  G. and Helsen,  J. and Veldhorst,  M.},
  year = {2023},
  month = jun 
}

@article{Xue2022,
  title = {Quantum logic with spin qubits crossing the surface code threshold},
  volume = {601},
  ISSN = {1476-4687},
  url = {http://dx.doi.org/10.1038/s41586-021-04273-w},
  number = {7893},
  journal = {Nature},
  publisher = {Springer Science and Business Media LLC},
  author = {Xue,  Xiao and Russ,  Maximilian and Samkharadze,  Nodar and Undseth,  Brennan and Sammak,  Amir and Scappucci,  Giordano and Vandersypen,  Lieven M. K.},
  year = {2022},
  month = jan,
  pages = {343–347}
}

@article{Noiri2022,
  title = {Fast universal quantum gate above the fault-tolerance threshold in silicon},
  volume = {601},
  ISSN = {1476-4687},
  url = {http://dx.doi.org/10.1038/s41586-021-04182-y},
  number = {7893},
  journal = {Nature},
  publisher = {Springer Science and Business Media LLC},
  author = {Noiri,  Akito and Takeda,  Kenta and Nakajima,  Takashi and Kobayashi,  Takashi and Sammak,  Amir and Scappucci,  Giordano and Tarucha,  Seigo},
  year = {2022},
  month = jan,
  pages = {338–342}
}

@article{PhysRevLett.88.186802,
  title = {Electron Spin Decoherence in Quantum Dots due to Interaction with Nuclei},
  author = {Khaetskii, Alexander V. and Loss, Daniel and Glazman, Leonid},
  journal = {Phys. Rev. Lett.},
  volume = {88},
  issue = {18},
  pages = {186802},
  numpages = {4},
  year = {2002},
  month = {Apr},
  publisher = {American Physical Society},
  url = {https://link.aps.org/doi/10.1103/PhysRevLett.88.186802}
}

@article{PhysRevB.83.165301,
  title = {Hyperfine interactions in silicon quantum dots},
  author = {Assali, Lucy V. C. and Petrilli, Helena M. and Capaz, Rodrigo B. and Koiller, Belita and Hu, Xuedong and Das Sarma, S.},
  journal = {Phys. Rev. B},
  volume = {83},
  issue = {16},
  pages = {165301},
  numpages = {5},
  year = {2011},
  month = {Apr},
  publisher = {American Physical Society},
  url = {https://link.aps.org/doi/10.1103/PhysRevB.83.165301}
}

@article{Petta2005,
  title = {Coherent Manipulation of Coupled Electron Spins in Semiconductor Quantum Dots},
  volume = {309},
  ISSN = {1095-9203},
  url = {http://dx.doi.org/10.1126/science.1116955},
  number = {5744},
  journal = {Science},
  publisher = {American Association for the Advancement of Science (AAAS)},
  author = {Petta,  J. R. and Johnson,  A. C. and Taylor,  J. M. and Laird,  E. A. and Yacoby,  A. and Lukin,  M. D. and Marcus,  C. M. and Hanson,  M. P. and Gossard,  A. C.},
  year = {2005},
  month = sep,
  pages = {2180–2184}
}

@article{Bermeister2014,
  title = {Charge noise,  spin-orbit coupling,  and dephasing of single-spin qubits},
  volume = {105},
  ISSN = {1077-3118},
  url = {http://dx.doi.org/10.1063/1.4901162},
  number = {19},
  journal = {Appl. Phys. Lett.},
  publisher = {AIP Publishing},
  author = {Bermeister,  Adam and Keith,  Daniel and Culcer,  Dimitrie},
  year = {2014},
  month = nov 
}

@article{PhysRevB.89.195302,
  title = {Electron spin relaxation due to charge noise},
  author = {Huang, Peihao and Hu, Xuedong},
  journal = {Phys. Rev. B},
  volume = {89},
  issue = {19},
  pages = {195302},
  numpages = {11},
  year = {2014},
  month = {May},
  publisher = {American Physical Society},
  url = {https://link.aps.org/doi/10.1103/PhysRevB.89.195302}
}

@article{RevModPhys.95.025003,
  title = {Semiconductor spin qubits},
  author = {Burkard, Guido and Ladd, Thaddeus D. and Pan, Andrew and Nichol, John M. and Petta, Jason R.},
  journal = {Rev. Mod. Phys.},
  volume = {95},
  issue = {2},
  pages = {025003},
  numpages = {58},
  year = {2023},
  month = {Jun},
  publisher = {American Physical Society},
  url = {https://link.aps.org/doi/10.1103/RevModPhys.95.025003}
}

@article{Eng2015,
  title = {Isotopically enhanced triple-quantum-dot qubit},
  volume = {1},
  ISSN = {2375-2548},
  url = {http://dx.doi.org/10.1126/sciadv.1500214},
  number = {4},
  journal = {Sci. Adv.},
  publisher = {American Association for the Advancement of Science (AAAS)},
  author = {Eng,  Kevin and Ladd,  Thaddeus D. and Smith,  Aaron and Borselli,  Matthew G. and Kiselev,  Andrey A. and Fong,  Bryan H. and Holabird,  Kevin S. and Hazard,  Thomas M. and Huang,  Biqin and Deelman,  Peter W. and Milosavljevic,  Ivan and Schmitz,  Adele E. and Ross,  Richard S. and Gyure,  Mark F. and Hunter,  Andrew T.},
  year = {2015},
  month = may 
}

@article{PioroLadrire2008,
  title = {Electrically driven single-electron spin resonance in a slanting Zeeman field},
  volume = {4},
  ISSN = {1745-2481},
  url = {http://dx.doi.org/10.1038/nphys1053},
  number = {10},
  journal = {Nat. Phys.},
  publisher = {Springer Science and Business Media LLC},
  author = {Pioro-Ladrière,  M. and Obata,  T. and Tokura,  Y. and Shin,  Y.-S. and Kubo,  T. and Yoshida,  K. and Taniyama,  T. and Tarucha,  S.},
  year = {2008},
  month = aug,
  pages = {776–779}
}

@article{Nowack2007,
  title = {Coherent Control of a Single Electron Spin with Electric Fields},
  volume = {318},
  ISSN = {1095-9203},
  url = {http://dx.doi.org/10.1126/science.1148092},
  number = {5855},
  journal = {Science},
  publisher = {American Association for the Advancement of Science (AAAS)},
  author = {Nowack,  K. C. and Koppens,  F. H. L. and Nazarov,  Yu. V. and Vandersypen,  L. M. K.},
  year = {2007},
  month = nov,
  pages = {1430–1433}
}

@article{Takeda2016,
  title = {A fault-tolerant addressable spin qubit in a natural silicon quantum dot},
  volume = {2},
  ISSN = {2375-2548},
  url = {http://dx.doi.org/10.1126/sciadv.1600694},
  number = {8},
  journal = {Sci. Adv.},
  publisher = {American Association for the Advancement of Science (AAAS)},
  author = {Takeda,  Kenta and Kamioka,  Jun and Otsuka,  Tomohiro and Yoneda,  Jun and Nakajima,  Takashi and Delbecq,  Matthieu R. and Amaha,  Shinichi and Allison,  Giles and Kodera,  Tetsuo and Oda,  Shunri and Tarucha,  Seigo},
  year = {2016},
  month = aug 
}

@article{Kha2015,
  title = {Do micromagnets expose spin qubits to charge and Johnson noise?},
  volume = {107},
  ISSN = {1077-3118},
  url = {http://dx.doi.org/10.1063/1.4934693},
  number = {17},
  journal = {Appl. Phys. Lett.},
  publisher = {AIP Publishing},
  author = {Kha,  Allen and Joynt,  Robert and Culcer,  Dimitrie},
  year = {2015},
  month = oct 
}

@article{Laucht2016,
  title = {A dressed spin qubit in silicon},
  volume = {12},
  ISSN = {1748-3395},
  url = {http://dx.doi.org/10.1038/nnano.2016.178},
  number = {1},
  journal = {Nat. Nanotechnol.},
  publisher = {Springer Science and Business Media LLC},
  author = {Laucht,  Arne and Kalra,  Rachpon and Simmons,  Stephanie and Dehollain,  Juan P. and Muhonen,  Juha T. and Mohiyaddin,  Fahd A. and Freer,  Solomon and Hudson,  Fay E. and Itoh,  Kohei M. and Jamieson,  David N. and McCallum,  Jeffrey C. and Dzurak,  Andrew S. and Morello,  A.},
  year = {2016},
  month = oct,
  pages = {61–66}
}

@article{Tanttu2024,
  title = {Assessment of the errors of high-fidelity two-qubit gates in silicon quantum dots},
  volume = {20},
  ISSN = {1745-2481},
  url = {http://dx.doi.org/10.1038/s41567-024-02614-w},
  number = {11},
  journal = {Nat. Phys.},
  publisher = {Springer Science and Business Media LLC},
  author = {Tanttu,  Tuomo and Lim,  Wee Han and Huang,  Jonathan Y. and Dumoulin Stuyck,  Nard and Gilbert,  Will and Su,  Rocky Y. and Feng,  MengKe and Cifuentes,  Jesus D. and Seedhouse,  Amanda E. and Seritan,  Stefan K. and Ostrove,  Corey I. and Rudinger,  Kenneth M. and Leon,  Ross C. C. and Huang,  Wister and Escott,  Christopher C. and Itoh,  Kohei M. and Abrosimov,  Nikolay V. and Pohl,  Hans-Joachim and Thewalt,  Michael L. W. and Hudson,  Fay E. and Blume-Kohout,  Robin and Bartlett,  Stephen D. and Morello,  Andrea and Laucht,  Arne and Yang,  Chih Hwan and Saraiva,  Andre and Dzurak,  Andrew S.},
  year = {2024},
  month = aug,
  pages = {1804–1809}
}

@article{Vahapoglu2021,
  title = {Single-electron spin resonance in a nanoelectronic device using a global field},
  volume = {7},
  ISSN = {2375-2548},
  url = {http://dx.doi.org/10.1126/sciadv.abg9158},
  number = {33},
  journal = {Sci. Adv.},
  publisher = {American Association for the Advancement of Science (AAAS)},
  author = {Vahapoglu,  Ensar and Slack-Smith,  James P. and Leon,  Ross C. C. and Lim,  Wee Han and Hudson,  Fay E. and Day,  Tom and Tanttu,  Tuomo and Yang,  Chih Hwan and Laucht,  Arne and Dzurak,  Andrew S. and Pla,  Jarryd J.},
  year = {2021},
  month = aug 
}

@article{PhysRevLett.110.263002,
  title = {Demonstration of a Dressed-State Phase Gate for Trapped Ions},
  author = {Tan, T. R. and Gaebler, J. P. and Bowler, R. and Lin, Y. and Jost, J. D. and Leibfried, D. and Wineland, D. J.},
  journal = {Phys. Rev. Lett.},
  volume = {110},
  issue = {26},
  pages = {263002},
  numpages = {5},
  year = {2013},
  month = {Jun},
  publisher = {American Physical Society},
  url = {https://link.aps.org/doi/10.1103/PhysRevLett.110.263002}
}

@article{Timoney2011,
  title = {Quantum gates and memory using microwave-dressed states},
  volume = {476},
  ISSN = {1476-4687},
  url = {http://dx.doi.org/10.1038/nature10319},
  DOI = {10.1038/nature10319},
  number = {7359},
  journal = {Nature},
  publisher = {Springer Science and Business Media LLC},
  author = {Timoney,  N. and Baumgart,  I. and Johanning,  M. and Varón,  A. F. and Plenio,  M. B. and Retzker,  A. and Wunderlich,  Ch.},
  year = {2011},
  month = aug,
  pages = {185–188}
}

@article{PhysRevA.99.063812,
  title = {Adiabatic population transfer of dressed spin states with quantum optimal control},
  author = {Wu, Shu-Hao and Amezcua, Mayra and Wang, Hailin},
  journal = {Phys. Rev. A},
  volume = {99},
  issue = {6},
  pages = {063812},
  numpages = {6},
  year = {2019},
  month = {Jun},
  publisher = {American Physical Society},
  url = {https://link.aps.org/doi/10.1103/PhysRevA.99.063812}
}

@article{PhysRevLett.113.237601,
  title = {Protecting a Solid-State Spin from Decoherence Using Dressed Spin States},
  author = {Golter, D. Andrew and Baldwin, Thomas K. and Wang, Hailin},
  journal = {Phys. Rev. Lett.},
  volume = {113},
  issue = {23},
  pages = {237601},
  numpages = {5},
  year = {2014},
  month = {Dec},
  publisher = {American Physical Society},
  url = {https://link.aps.org/doi/10.1103/PhysRevLett.113.237601}
}

@article{PhysRevA.104.062415,
  title = {Pulse engineering of a global field for robust and universal quantum computation},
  author = {Hansen, Ingvild and Seedhouse, Amanda E. and Saraiva, Andre and Laucht, Arne and Dzurak, Andrew S. and Yang, Chih Hwan},
  journal = {Phys. Rev. A},
  volume = {104},
  issue = {6},
  pages = {062415},
  numpages = {11},
  year = {2021},
  month = {Dec},
  publisher = {American Physical Society},
  url = {https://link.aps.org/doi/10.1103/PhysRevA.104.062415}
}

@article{Tsoukalas2026,
  title = {A dressed singlet-triplet qubit in germanium},
  volume = {17},
  ISSN = {2041-1723},
  url = {http://dx.doi.org/10.1038/s41467-025-65569-3},
  number = {1},
  journal = {Nat. Commun.},
  publisher = {Springer Science and Business Media LLC},
  author = {Tsoukalas,  K. and von L\"{u}pke,  U. and Orekhov,  A. and Hetényi,  B. and Seidler,  I. and Sommer,  L. and Kelly,  E. G. and Massai,  L. and Aldeghi,  M. and Pita-Vidal,  M. and Hendrickx,  N. W. and Bedell,  S. W. and Paredes,  S. and Schupp,  F. J. and Mergenthaler,  M. and Salis,  G. and Fuhrer,  A. and Harvey-Collard,  P.},
  year = {2026},
  month = jan 
}

@article{Huang2024,
  title = {High-fidelity spin qubit operation and algorithmic initialization above 1 K},
  volume = {627},
  ISSN = {1476-4687},
  url = {http://dx.doi.org/10.1038/s41586-024-07160-2},
  number = {8005},
  journal = {Nature},
  publisher = {Springer Science and Business Media LLC},
  author = {Huang,  Jonathan Y. and Su,  Rocky Y. and Lim,  Wee Han and Feng,  MengKe and van Straaten,  Barnaby and Severin,  Brandon and Gilbert,  Will and Dumoulin Stuyck,  Nard and Tanttu,  Tuomo and Serrano,  Santiago and Cifuentes,  Jesus D. and Hansen,  Ingvild and Seedhouse,  Amanda E. and Vahapoglu,  Ensar and Leon,  Ross C. C. and Abrosimov,  Nikolay V. and Pohl,  Hans-Joachim and Thewalt,  Michael L. W. and Hudson,  Fay E. and Escott,  Christopher C. and Ares,  Natalia and Bartlett,  Stephen D. and Morello,  Andrea and Saraiva,  Andre and Laucht,  Arne and Dzurak,  Andrew S. and Yang,  Chih Hwan},
  year = {2024},
  month = mar,
  pages = {772–777}
}

@article{Cohen2016,
  title = {Continuous dynamical decoupling utilizing time‐dependent detuning},
  volume = {65},
  ISSN = {1521-3978},
  url = {http://dx.doi.org/10.1002/prop.201600071},
  number = {6–8},
  journal = {Fortschr. Phys.},
  publisher = {Wiley},
  author = {Cohen,  I. and Aharon,  N. and Retzker,  A.},
  year = {2016},
  month = nov 
}

@article{Wang2020,
  title = {Coherence protection and decay mechanism in qubit ensembles under concatenated continuous driving},
  volume = {22},
  ISSN = {1367-2630},
  url = {http://dx.doi.org/10.1088/1367-2630/abd2e5},
  number = {12},
  journal = {New J. Phys.},
  publisher = {IOP Publishing},
  author = {Wang,  Guoqing and Liu,  Yi-Xiang and Cappellaro,  Paola},
  year = {2020},
  month = dec,
  pages = {123045}
}

@article{Cai2012,
  title = {Robust dynamical decoupling with concatenated continuous driving},
  volume = {14},
  ISSN = {1367-2630},
  url = {http://dx.doi.org/10.1088/1367-2630/14/11/113023},
  number = {11},
  journal = {New J. Phys.},
  publisher = {IOP Publishing},
  author = {Cai,  J-M and Naydenov,  B and Pfeiffer,  R and McGuinness,  L P and Jahnke,  K D and Jelezko,  F and Plenio,  M B and Retzker,  A},
  year = {2012},
  month = nov,
  pages = {113023}
}

@article{PhysRevA.96.013850,
  title = {Experimental realization of time-dependent phase-modulated continuous dynamical decoupling},
  author = {Farfurnik, D. and Aharon, N. and Cohen, I. and Hovav, Y. and Retzker, A. and Bar-Gill, N.},
  journal = {Phys. Rev. A},
  volume = {96},
  issue = {1},
  pages = {013850},
  numpages = {6},
  year = {2017},
  month = {Jul},
  publisher = {American Physical Society},
  url = {https://link.aps.org/doi/10.1103/PhysRevA.96.013850}
}

@article{Kuno2026,
  title = {Robust spin-qubit control in a natural Si-MOS quantum dot using phase modulation},
  volume = {12},
  ISSN = {2056-6387},
  url = {http://dx.doi.org/10.1038/s41534-026-01185-3},
  number = {1},
  journal = {npj Quantum Inf.},
  publisher = {Springer Science and Business Media LLC},
  author = {Kuno,  Takuma and Utsugi,  Takeru and Ramsay,  Andrew J. and Mertig,  Normann and Lee,  Noriyuki and Yanagi,  Itaru and Mine,  Toshiyuki and Kusuno,  Nobuhiro and Mizokuchi,  Raisei and Nakajima,  Takashi and Saito,  Shinichi and Hisamoto,  Digh and Tsuchiya,  Ryuta and Yoneda,  Jun and Kodera,  Tetsuo and Mizuno,  Hiroyuki},
  year = {2026},
  month = jan 
}

@article{Nielsen2021,
  title = {Gate Set Tomography},
  volume = {5},
  ISSN = {2521-327X},
  url = {http://dx.doi.org/10.22331/q-2021-10-05-557},
  journal = {Quantum},
  publisher = {Verein zur Forderung des Open Access Publizierens in den Quantenwissenschaften},
  author = {Nielsen,  Erik and Gamble,  John King and Rudinger,  Kenneth and Scholten,  Travis and Young,  Kevin and Blume-Kohout,  Robin},
  year = {2021},
  month = oct,
  pages = {557}
}

@article{Ni2025,
  title = {SWAP Gate for Spin Qubits Based on Silicon Devices Integrated with a Micromagnet},
  volume = {25},
  ISSN = {1530-6992},
  url = {http://dx.doi.org/10.1021/acs.nanolett.4c05540},
  number = {10},
  journal = {Nano Lett.},
  publisher = {American Chemical Society (ACS)},
  author = {Ni,  Ming and Ma,  Rong-Long and Kong,  Zhen-Zhen and Xue,  Xiao and Zhu,  Sheng-Kai and Wang,  Chu and Li,  Ao-Ran and Chu,  Ning and Liao,  Wei-Zhu and Cao,  Gang and Wang,  Gui-Lei and Hu,  Xuedong and Jiang,  Hong-Wen and Li,  Hai-Ou and Guo,  Guo-Ping},
  year = {2025},
  month = feb,
  pages = {3766–3772}
}

@article{Chu2025,
  title = {Single-qubit anisotropy induced by micromagnet in Si-MOS quantum dot},
  ISSN = {1882-0786},
  url = {http://dx.doi.org/10.35848/1882-0786/adaad7},
  journal = {Appl. Phys. Express},
  publisher = {IOP Publishing},
  author = {Chu,  Ning and Zhang,  Xin and Ma,  Rong-Long and Kong,  Zhen-Zhen and Liao,  Wei-Zhu and Zhu,  Sheng-Kai and Wang,  Chu and Li,  Ao-Ran and Wang,  Guilei and Cao,  Gang and Li,  Hai-ou and Guo,  Guo-Ping},
  year = {2025},
  month = jan 
}

@article{Elzerman2004,
  title = {Single-shot read-out of an individual electron spin in a quantum dot},
  volume = {430},
  ISSN = {1476-4687},
  url = {http://dx.doi.org/10.1038/nature02693},
  number = {6998},
  journal = {Nature},
  publisher = {Springer Science and Business Media LLC},
  author = {Elzerman,  J. M. and Hanson,  R. and Willems van Beveren,  L. H. and Witkamp,  B. and Vandersypen,  L. M. K. and Kouwenhoven,  L. P.},
  year = {2004},
  month = jul,
  pages = {431–435}
}

@article{Wang2021,
  title = {Observation of the high-order Mollow triplet by quantum mode control with concatenated continuous driving},
  volume = {103},
  ISSN = {2469-9934},
  url = {http://dx.doi.org/10.1103/PhysRevA.103.022415},
  number = {2},
  journal = {Phys. Rev. A},
  publisher = {American Physical Society (APS)},
  author = {Wang,  Guoqing and Liu,  Yi-Xiang and Cappellaro,  Paola},
  year = {2021},
  month = feb 
}

@article{PhysRev.188.1969,
  title = {Power Spectrum of Light Scattered by Two-Level Systems},
  author = {Mollow, B. R.},
  journal = {Phys. Rev.},
  volume = {188},
  issue = {5},
  pages = {1969--1975},
  numpages = {0},
  year = {1969},
  month = {Dec},
  publisher = {American Physical Society},
  url = {https://link.aps.org/doi/10.1103/PhysRev.188.1969}
}

@article{BlumeKohout2017,
  title = {Demonstration of qubit operations below a rigorous fault tolerance threshold with gate set tomography},
  volume = {8},
  ISSN = {2041-1723},
  url = {http://dx.doi.org/10.1038/ncomms14485},
  number = {1},
  journal = {Nat. Commun.},
  publisher = {Springer Science and Business Media LLC},
  author = {Blume-Kohout,  Robin and Gamble,  John King and Nielsen,  Erik and Rudinger,  Kenneth and Mizrahi,  Jonathan and Fortier,  Kevin and Maunz,  Peter},
  year = {2017},
  month = feb 
}

@article{PRXQuantum.3.020335,
  title = {A Taxonomy of Small Markovian Errors},
  author = {Blume-Kohout, Robin and da Silva, Marcus P. and Nielsen, Erik and Proctor, Timothy and Rudinger, Kenneth and Sarovar, Mohan and Young, Kevin},
  journal = {PRX Quantum},
  volume = {3},
  issue = {2},
  pages = {020335},
  numpages = {21},
  year = {2022},
  month = {May},
  publisher = {American Physical Society},
  url = {https://link.aps.org/doi/10.1103/PRXQuantum.3.020335}
}

@article{PhysRevA.77.012307,
  title = {Randomized benchmarking of quantum gates},
  author = {Knill, E. and Leibfried, D. and Reichle, R. and Britton, J. and Blakestad, R. B. and Jost, J. D. and Langer, C. and Ozeri, R. and Seidelin, S. and Wineland, D. J.},
  journal = {Phys. Rev. A},
  volume = {77},
  issue = {1},
  pages = {012307},
  numpages = {7},
  year = {2008},
  month = {Jan},
  publisher = {American Physical Society},
  url = {https://link.aps.org/doi/10.1103/PhysRevA.77.012307}
}

@article{Takeda2018,
  title = {Optimized electrical control of a {S}i/{S}i{G}e spin qubit in the presence of an induced frequency shift},
  volume = {4},
  ISSN = {2056-6387},
  url = {http://dx.doi.org/10.1038/s41534-018-0105-z},
  number = {1},
  journal = {npj Quantum Inf.},
  publisher = {Springer Science and Business Media LLC},
  author = {Takeda,  K. and Yoneda,  J. and Otsuka,  T. and Nakajima,  T. and Delbecq,  M. R. and Allison,  G. and Hoshi,  Y. and Usami,  N. and Itoh,  K. M. and Oda,  S. and Kodera,  T. and Tarucha,  S.},
  year = {2018},
  month = oct 
}

@article{Philips2022,
  title = {Universal control of a six-qubit quantum processor in silicon},
  volume = {609},
  ISSN = {1476-4687},
  url = {http://dx.doi.org/10.1038/s41586-022-05117-x},
  number = {7929},
  journal = {Nature},
  publisher = {Springer Science and Business Media LLC},
  author = {Philips,  Stephan G. J. and Mądzik,  Mateusz T. and Amitonov,  Sergey V. and de Snoo,  Sander L. and Russ,  Maximilian and Kalhor,  Nima and Volk,  Christian and Lawrie,  William I. L. and Brousse,  Delphine and Tryputen,  Larysa and Wuetz,  Brian Paquelet and Sammak,  Amir and Veldhorst,  Menno and Scappucci,  Giordano and Vandersypen,  Lieven M. K.},
  year = {2022},
  month = sep,
  pages = {919–924}
}

@article{PhysRevX.13.041015,
  title = {Hotter is Easier: Unexpected Temperature Dependence of Spin Qubit Frequencies},
  author = {Undseth, Brennan and Pietx-Casas, Oriol and Raymenants, Eline and Mehmandoost, Mohammad and M\k{a}dzik, Mateusz T. and Philips, Stephan G. J. and de Snoo, Sander L. and Michalak, David J. and Amitonov, Sergey V. and Tryputen, Larysa and Wuetz, Brian Paquelet and Fezzi, Viviana and Esposti, Davide Degli and Sammak, Amir and Scappucci, Giordano and Vandersypen, Lieven M. K.},
  journal = {Phys. Rev. X},
  volume = {13},
  issue = {4},
  pages = {041015},
  numpages = {18},
  year = {2023},
  month = {Oct},
  publisher = {American Physical Society},
  url = {https://link.aps.org/doi/10.1103/PhysRevX.13.041015}
}

@article{PhysRevApplied.21.014044,
  title = {Single-spin-qubit geometric gate in a silicon quantum dot},
  author = {Ma, Rong-Long and Li, Ao-Ran and Wang, Chu and Kong, Zhen-Zhen and Liao, Wei-Zhu and Ni, Ming and Zhu, Sheng-Kai and Chu, Ning and Zhang, Chengxian and Liu, Di and Cao, Gang and Wang, Gui-Lei and Li, Hai-Ou and Guo, Guo-Ping},
  journal = {Phys. Rev. Appl.},
  volume = {21},
  issue = {1},
  pages = {014044},
  numpages = {10},
  year = {2024},
  month = {Jan},
  publisher = {American Physical Society},
  url = {https://link.aps.org/doi/10.1103/PhysRevApplied.21.014044}
}

@article{RimbachRuss2023,
  title = {Simple framework for systematic high-fidelity gate operations},
  volume = {8},
  ISSN = {2058-9565},
  url = {http://dx.doi.org/10.1088/2058-9565/acf786},
  number = {4},
  journal = {Quantum Sci. Technol.},
  publisher = {IOP Publishing},
  author = {Rimbach-Russ,  Maximilian and Philips,  Stephan G J and Xue,  Xiao and Vandersypen,  Lieven M K},
  year = {2023},
  month = sep,
  pages = {045025}
}

@article{Nielsen2020,
  title = {Probing quantum processor performance with pyGSTi},
  volume = {5},
  ISSN = {2058-9565},
  url = {http://dx.doi.org/10.1088/2058-9565/ab8aa4},
  number = {4},
  journal = {Quantum Sci. Technol.},
  publisher = {IOP Publishing},
  author = {Nielsen,  Erik and Rudinger,  Kenneth and Proctor,  Timothy and Russo,  Antonio and Young,  Kevin and Blume-Kohout,  Robin},
  year = {2020},
  month = jul,
  pages = {044002}
}

@misc{https://doi.org/10.48550/arxiv.2601.11245,
  url = {https://arxiv.org/abs/2601.11245},
  author = {Kuno,  Takuma and Utsugi,  Takeru and Ramsay,  Andrew J. and Mertig,  Normann and Lee,  Noriyuki and Yanagi,  Itaru and Mine,  Toshiyuki and Kusuno,  Nobuhiro and Arimoto,  Hideo and Beyne,  Sofie and Jussot,  Julien and Kubicek,  Stefan and Canvel,  Yann and Godfrin,  Clement and Raes,  Bart and Shimura,  Yosuke and Loo,  Roger and Baudot,  Sylvain and Wan,  Danny and De Greve,  Kristiaan and Saito,  Shinichi and Hisamoto,  Digh and Tsuchiya,  Ryuta and Kodera,  Tetsuo and Mizuno,  Hiroyuki},
  title = {Concatenated continuous driving of silicon qubit by amplitude and phase modulation},
  publisher = {arXiv},
  year = {2026},
  copyright = {Creative Commons Attribution 4.0 International}
}

@article{PhysRevA.96.022330,
  title = {Efficient $Z$ gates for quantum computing},
  author = {McKay, David C. and Wood, Christopher J. and Sheldon, Sarah and Chow, Jerry M. and Gambetta, Jay M.},
  journal = {Phys. Rev. A},
  volume = {96},
  issue = {2},
  pages = {022330},
  numpages = {8},
  year = {2017},
  month = {Aug},
  publisher = {American Physical Society},
  doi = {10.1103/PhysRevA.96.022330},
  url = {https://link.aps.org/doi/10.1103/PhysRevA.96.022330}
}

@article{Liao2026CCD,
  author = {Liao, Wei-Zhu and Li, Ao-Ran and Kong, Zhen-Zhen and Luo, Gang and Liu, Di and Wang, Gui-Lei and Cao, Gang and Li, Hai-Ou and Guo, Guo-Ping},
  title = {Enhancing idle gate coherence through concatenated continuous driving in {SiMOS} quantum dot},
  journal = {Chin. Phys. B},
  year = {2026},
  note = {Accepted manuscript},
  doi = {10.1088/1674-1056/ae7dbb},
  url = {https://doi.org/10.1088/1674-1056/ae7dbb}
}
\setlength{\intextsep}{8pt}

\begin{table}[H]
\caption{\label{table1}\textbf{Parameter set for the implementation of the FM-CCD single-qubit.}
}
\begin{ruledtabular}
\begin{tabular}{cccc}
\textrm{gate}&
\textrm{$\phi_0$}&
\textrm{$\theta_m$}&
\textrm{$\epsilon_m$}\\[2pt]
\colrule
\noalign{\vspace{2pt}}   
idle & 0 & 0 & $\omega_m/4, \epsilon_m t_C=2\pi$\\
$X_\pi/2$ & $-\pi/2$ & $\pi/2$ & $\omega_m/4, \epsilon_m t_C=\pi/2$\\
$Y_\pi/2$ & 0 & $\pi/2$ & $\omega_m/4, \epsilon_m t_C=\pi/2$\\
\end{tabular}
\end{ruledtabular}
\end{table}

\end{document}